\documentclass[twocolumn,prb,lengthcheck,citeautoscript,superscriptaddress,longbibliography]{revtex4-2}

\usepackage{amssymb}
\usepackage{amsmath}
\usepackage{graphicx}
\usepackage{bm}
\usepackage{braket}
\usepackage{float}
\usepackage{MnSymbol}
\usepackage{verbatim}
\usepackage{enumerate}
\usepackage{amsfonts}
\usepackage{mathtools}
\usepackage{color,soul}
\usepackage{times}
\usepackage[dvipsnames,svgnames,table]{xcolor}
\usepackage{hyperref}
\usepackage[english]{babel}
\usepackage{orcidlink}
\usepackage[export]{adjustbox}
\usepackage{physics}
\usepackage{tensor}
\usepackage{bbm}

\hypersetup{
pdfstartview={FitH},
colorlinks=true,    
linkcolor=NavyBlue, 
citecolor=Blue,   
filecolor=NavyBlue, 
urlcolor=NavyBlue   
}

\newcommand{\ve}{\varepsilon}
\newcommand{\bea}{\begin{eqnarray}}
\newcommand{\eea}{\end{eqnarray}}
\newcommand{\be}{\begin{equation}}
\newcommand{\ee}{\end{equation}}

\newcommand{\ci}{\mathrm{i}}
\newcommand{\la}{\langle} 
\newcommand{\ra}{\rangle}
\newcommand{\bk}{\bm{k}}
\newcommand{\xv}{\hat{\bm{x}}}
\newcommand{\yv}{\hat{\bm{y}}}

\newcommand{\avg}[1]{\langle #1\rangle}
\newcommand{\gf}[2]{\langle\!\langle #1;#2\rangle\!\rangle}

\newcommand{\hc}{\mathrm{h.c.}}

\newcommand{\Hcal}{\mathcal H}

\begin{document}
\title{On the fate of the anomalous edge modes in cavity quantum materials with many fermions}
\author{Valentina C. Barroso\orcidlink{0009-0007-6640-8235}}
\affiliation{Centro At{\'{o}}mico Bariloche and Instituto Balseiro,
Comisi\'on Nacional de Energ\'{\i}a At\'omica (CNEA)- Universidad Nacional de Cuyo (UNCUYO), 8400 Bariloche, Argentina.}
\affiliation{Instituto de Nanociencia y Nanotecnolog\'{i}a (INN-Bariloche), Consejo Nacional de Investigaciones Cient\'{\i}ficas y T\'ecnicas (CONICET), Argentina.}
\author{Pablo S. Cornaglia\orcidlink{0000-0003-4991-6573}}
\affiliation{Centro At{\'{o}}mico Bariloche and Instituto Balseiro,
Comisi\'on Nacional de Energ\'{\i}a At\'omica (CNEA)- Universidad Nacional de Cuyo (UNCUYO), 8400 Bariloche, Argentina.}
\affiliation{Instituto de Nanociencia y Nanotecnolog\'{i}a (INN-Bariloche), Consejo Nacional de Investigaciones Cient\'{\i}ficas y T\'ecnicas (CONICET), Argentina.}
\author{Gonzalo Usaj\orcidlink{0000-0002-3044-5778}}
\affiliation{Centro At{\'{o}}mico Bariloche and Instituto Balseiro,
Comisi\'on Nacional de Energ\'{\i}a At\'omica (CNEA)- Universidad Nacional de Cuyo (UNCUYO), 8400 Bariloche, Argentina.}
\affiliation{Instituto de Nanociencia y Nanotecnolog\'{i}a (INN-Bariloche), Consejo Nacional de Investigaciones Cient\'{\i}ficas y T\'ecnicas (CONICET), Argentina.}
\date{\today}
\begin{abstract}
Vacuum fluctuations in a cavity can modify the properties of an embedded material when properly engineered. This offers a route to Hamiltonian engineering that complements the much better established Floquet engineering, in which classical periodic drives are used, for example, to imprint nonequilibrium topological properties onto a system. A hallmark of these topological Floquet systems is the appearance of anomalous edge states pinned to the boundary of the Floquet (quasienergy) zone; they originate from resonant processes induced by the drive and have no counterpart in the corresponding static system. Since the cavity setup can be viewed as the quantum limit of a Floquet drive, one might expect this phenomenology to carry over essentially unchanged. This expectation holds for a single particle, but breaks down once many particles are present: Pauli blocking and the cavity vacuum cut-off then close the topological (polariton) gap, rendering the anomalous edge states undetectable in linear transport measurements. In one dimension, the spectral function of the cavity boson still reveals their presence in finite samples. We illustrate these results with two one-dimensional models. The anomalous polariton gap closing is general, and we show that it also applies to graphene in a chiral cavity.
\end{abstract}
\maketitle
\section{Introduction}
Cavity quantum materials (CQM) \cite{Schlawin_CavityQuantumMaterials_2022} refer to materials embedded in a quantized bosonic environment where the coupling between matter and cavity modes is used to tailor the properties of the material. Since the cavity field is a dynamical quantum degree of freedom, even in its ground state  vacuum fluctuations can dress electronic states and ge\-nerate matter-boson processes that modify the fermionic band structure and, potentially, its topology---or more precisely the topology of the  hybrid system \cite{kibisBandGapGraphene2011,Wang2019,Dmytruk_ControllingTopologicalPhases_2022,Appugliese_BreakdownTopologicalProtection_2022, Masuki_BerryPhaseTopology_2023,nguyenElectronPhotonChernNumber2023,Nguyen_ElectronConductanceManybody_2024}.

Some of the recent ideas behind CQM can be traced back to the concepts behind Floquet engineering \cite{Oka2009,Kitagawa2010,Lindner2011,Rudner_AnomalousEdgeStates_2013,Rudner_BandStructureEngineering_2020}. In Floquet systems, a classical periodic drive produces non-equilibrium stationary states with properties absent in equilibrium, including topologically protected chiral edge states \cite{Kitagawa2010,Lindner2011,Katan_2013,Perez-Piskunow2014,Usaj2014a}. At the single-particle level, the analogy with a quantized cavity is particularly straightforward: the boson-number sectors play the role of Floquet replicas in Sambe space. In the large-occupation limit the cavity approaches the classical driven regime \cite{Sentef_QuantumClassicalCrossover_2020}, while the quantum cavity accesses the complementary regime in which vacuum fluctuations dominate. Although the cavity matrix elements depend explicitly on the boson occupation, rather than only on the difference between replica indices as in Floquet theory, this distinction does not conceptually modify the single-particle topological structure, apart from renormalizing effective parameters which, indeed,  might potentially drive topological transitions.

This correspondence has led to the identification of cavity counterparts of several Floquet topological phases, including gap openings \cite{kibisBandGapGraphene2011,Wang2019,Dag_EngineeringTopologyGraphene_2024} and edge states \cite{Masuki_BerryPhaseTopology_2023,Perez-Gonzalez_LightmatterCorrelationsQuantum_2025,Perez-Gonzalez_QuantumOriginAnomalous_2024,Karle_HybridLightmatterBoundaries_2025}. In particular, cavity systems can exhibit states associated with both the central and zone-boundary Floquet gaps. The former can be understood as fermionic states dressed by virtual bosonic fluctuations, whereas the latter arise from resonant hybridization between different boson-number sectors and are therefore polaritonic realizations of anomalous Floquet edge states \cite{Rudner_AnomalousEdgeStates_2013,PeraltaGavensky2025,PeraltaGavensky2026}. The bulk topology of the hybrid cavity-matter system can be characterized using conventional markers, such as the Chern number or the Zak phase, when applied to the hybrid eigenstates of the system. This is facilitated by the fact that the physical bosonic Fock space is bounded from below by the vacuum, in contrast to the unbounded replica space of Floquet theory, thus removing the complication of dealing with such unbounded spectra \cite{PeraltaGavensky2025,PeraltaGavensky2026} and intrinsically incorporating the truncation method used in Floquet theory \cite{Rudner_AnomalousEdgeStates_2013}. 

This picture, however, is based on a single-particle description. Once more fermions are introduced, the quantum nature of the cavity field leads to effects that have no direct counterpart in the Floquet problem. First, exchange of cavity bosons generates effective fermion-fermion interactions, correlating particle-hole excitations at different momenta \cite{Eckhardt_QuantumFloquetEngineering_2022,Liu_CavitymediatedElectronelectronInteractions_2025,Passetti_CavityLightMatterEntanglement_2023}. Second, the fermions act back on the cavity and renormalize its properties, including the cavity frequency \cite{Eckhardt_QuantumFloquetEngineering_2022,Dmytruk_ControllingTopologicalPhases_2022}. Finally, the Fermi sea imposes Pauli-blocking constraints on the resonant matter-boson transitions responsible for the polariton states. This is different from what happens under a classical drive, where the Floquet gaps are single-particle properties present at any filling and Pauli exclusion only controls which Floquet states are populated \cite{Liu2025} (there is a precise time correlation among single particle states); in the cavity vacuum, instead,  we will show that it can remove the resonant gap itself. Therefore, the quantum cavity introduces additional correlations, vacuum cutoffs and a self-consistent matter-boson dynamics that are absent in the classical-drive limit. The fate of the anomalous cavity states can therefore no longer be inferred, in principle, directly from their single-particle counterparts.

In this work, we investigate this many-fermion regime and explicitly show that the presence of the Fermi sea can close the polariton gap associated with the anomalous cavity states as either the cavity frequency or the electronic density is varied. The gap closing results from Pauli blocking of the resonant matter-boson transitions and is accompanied by the disappearance of the associated topological edge modes. Consequently, and different from the Floquet regime, the anomalous edge states become inaccessible to linear electronic transport (meaning transport at the Fermi energy). This result is particularly relevant when analyzing the topological properties of realistic materials such as graphene \cite{nguyenElectronPhotonChernNumber2023,Karle_HybridLightmatterBoundaries_2025}. It should also be noted that because the fermion-boson coupling scales as $1/\sqrt{V}$, with $V$ the volume of the cavity, and in the absence of a superradiant phase \cite{Nataf_NogoTheoremSuperradiant_2010,Andolina_CavityQuantumElectrodynamics_2019}, the effect of the cavity on the fermions is mesoscopic in character, that is, observable only in small samples (for a single bosonic mode).  

The disappearance of the polariton edge modes from the electronic spectrum for certain fillings, however, does not imply that they do not appear as excited  states at different fillings or that their underlying cavity physics is lost. Indeed, we show that, in finite $1$D samples, the spectral function of the cavity boson retains a clear signature of the polariton states. Cavity spectroscopy therefore provides a complementary probe of Floquet-like topology  in the many-fermion regime where linear electronic transport loses sensitivity to the anomalous edge states. We demonstrate these effects in two representative one-dimensional models, where the roles of the electronic filling, cavity frequency, and matter-boson coupling can be analyzed explicitly. The $2$D case is briefly discussed.

\section{Single vs. many-particle cavity physics}
It is instructive to start with a brief summary of the basic physical effects associated with coupling a fermionic system to a quantized cavity mode. For that purpose, and to make the discussion simpler, we introduce a generic two-band model whose Hamiltonian, within the dipolar approximation, can be written as
\bea
\label{eq:H_general}
H&=&\hbar\omega_c\, a^{\dagger}a^{}+\sum_{\bk,\sigma} \ve_{\bk\sigma}\,c_{\bk\sigma}^\dagger c_{\bk\sigma}^{}\\
\nonumber
&&+\sum_{\bk,\sigma,\sigma'}\sum_{n,m}\chi_{\sigma\sigma'}^{nm}(\bk)\,c_{\bk\sigma}^\dagger c_{\bk\sigma'}^{}\ket{n}\bra{m}\,,
\eea
where $c_{\bk\sigma}^\dagger$ ($c_{\bk\sigma}$) creates (annihilates) a spinless fermion in band $\sigma=\pm$ with bare energy $\ve_{\bk\sigma}$ and crystal momentum $\bk$. The operators $a^\dagger$ and $a$ create and annihilate a boson in the cavity mode, with energy $\hbar\omega_c$, and $\ket{n}=(a^\dagger)^n\ket{0}/\sqrt{n!}$ denotes a bosonic Fock state. The matrix elements $\chi_{\sigma\sigma'}^{nm}(\bk)$ describe the matter-boson coupling. Their explicit form will not be needed here; for photons they can be obtained from the corresponding Peierls substitution, while for phonons they are typically proportional to the phonon displacement (see below).  By the dipolar approximation we mean that the spatial dependence of the bosonic mode can be neglected, so that crystal momentum remains a good quantum number for a translationally invariant system. An important consequence is that the matter-boson coupling only produces \emph{vertical} transitions: the crystal momentum is conserved while the fermion can change bands by absorbing or emitting cavity bosons. 

\begin{figure}
    \centering
    \includegraphics[width=0.9\linewidth]{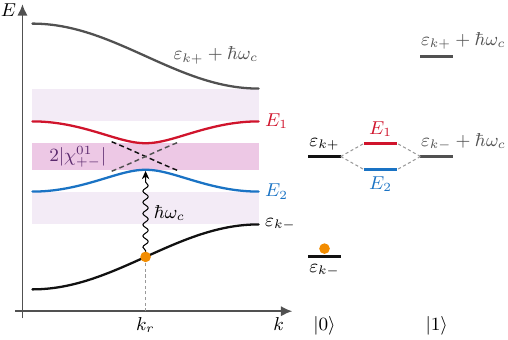}
    \caption{Schematic single-particle spectrum of a two-band system coupled to a single cavity mode, showing the bands in the zero-boson (black) and one-boson (gray) sectors. At the resonant momentum $k_r$, defined by $\varepsilon_{k+}=\varepsilon_{k-}+\hbar\omega_c$, the bands hybridize into the polariton branches $E_{1,2}$, opening a polaritonic gap of size $2|\chi^{01}_{+-}|$ (darker shading). The level diagram on the right shows the corresponding states at $k=k_r$.}
    \label{fig:single_particle_bands}
\end{figure}

\textit{Single particle}.---For a single fermion, only one value of $\bk$ is
relevant at a time. One can regard $\bk$ as the momentum of a particle injected into the vacuum state when calculating the single-particle spectral function. For fixed $\bk$, the problem is therefore equivalent to two electronic levels, $\ve_{\bk+}$ and  $\ve_{\bk-}$, coupled to a bosonic mode, i.e., a generalized quantum Rabi model, see Fig. \ref{fig:single_particle_bands}. The basic consequence is the hybridization of fermionic and bosonic states and the formation of  polariton levels. The corresponding fermionic spectral function is
\begin{equation}
A(\bk,\omega)=-\frac{1}{\pi}\mathrm{Im}
\sum_{m,\sigma}
\frac{
\left|\langle \phi_m|c^\dagger_{\bk\sigma}|0\rangle\right|^2
}{
\omega+i\eta-E_m
},
\label{eq:A_single}
\end{equation}
where $\ket{0}$ denotes the vacuum of both fermions and bosons, while
$\ket{\phi_m}$ and $E_m$ are the eigenstates and eigenenergies of the
one-fermion problem. Since the particle is injected without bosons, the
spectral function probes the zero-boson component of the hybridized 
eigenstates.
The lowest-energy state $\ket{\phi_0}$ is continuously connected to the
bare lower-band state. Virtual bosonic fluctuations shift its energy, but
there is no level splitting because the bosonic Fock space terminates at the
vacuum---this is true for each $\bm{k}$ so the lower band does not have gaps. The situation is different for the first excited states. At the resonance condition $\varepsilon_{\bk+}=\varepsilon_{\bk-}+\hbar\omega_c$, the states
$c^\dagger_{\bk+}\ket{0}$ and $c^\dagger_{\bk-}a^\dagger\ket{0}$ become degenerate and hybridize. To lowest order in the matter-boson coupling, the resulting polariton states are 
\begin{equation}
\ket{\phi_{1,2}}=\frac{1}{\sqrt{2}}\left(c^\dagger_{\bk+}\ket{0}\pm e^{-\ci\mathrm{arg}[\chi_{+-}^{01}(\bk)]}
c^\dagger_{\bk-}a^\dagger\ket{0}\right),
\end{equation}
with energies $E_{1,2}=\varepsilon_{\bk+}\pm|\chi_{+-}^{01}(\bk)|$.
The resonant hybridization therefore opens a polaritonic gap in
$A(\bk,\omega)$, as illustrated in Fig.~\ref{fig:single_particle_bands}.
This is the cavity counterpart of the anomalous Floquet gap.

As mentioned above, the absence of an analogous gap at the bottom of the spectrum is due to the fact that  the vacuum is the lowest bosonic sector and there is no sector with negative boson number with which it can hybridize. If the cavity is prepared with a finite occupation $n_B$, additional sectors such as $n_B-1$ become available and analogous resonant gaps can appear. In the large-occupation limit, the cavity approaches the semiclassical periodically driven regime, and the Floquet description is recovered \cite{Sentef_QuantumClassicalCrossover_2020}.

There is then a clear connection with Floquet topology. The different
boson sectors play the role of Floquet replicas, so that the same sequence of resonant hybridization responsible for Floquet gaps can occur in the cavity problem and so essentially the same edge state physics. The essential additional feature is that the bosonic degree of freedom remains a genuine quantum subsystem, and the resulting edge states can therefore have a finite polaritonic component.

\textit{Many particles}.---The situation changes once a finite density of
fermions is present. Two effects then become particularly important:
Pauli blocking of the resonant matter-boson transitions and interactions
mediated by the quantum cavity field. The former is especially relevant
in the resonant regime considered here. In the many-body case, the single-particle spectral function is
\begin{eqnarray}
\nonumber
A(\bk,\omega)=-\frac{1}{\pi}\mathrm{Im}\sum_{m,\sigma}
&&\,\,\left[\frac{\left|\langle \phi_m^{N+1}|c^\dagger_{\bk\sigma}|GS\rangle\right|^2
}{\omega+i\eta-(E_m^{N+1}-E_\mathrm{GS}^N)}\right.\\
&&\left.+\frac{\left|\langle \phi_m^{N-1}|c_{\bk\sigma}|GS\rangle\right|^2
}{\omega+i\eta-(E_\mathrm{GS}^N-E_m^{N-1})}
\right],
\label{eq:A_MB}
\end{eqnarray}
where $\ket{GS}$ is the ground state of the coupled system with $N$
fermions and energy $E_\mathrm{GS}^N$ and $|\phi_m^{N_p}\ra$ denotes an eigenstate of the coupled system with $N_p$ fermions and energy $E_m^{N_p}$. To fix ideas, let us consider the case where $\ket{GS}$ is well described by the uncoupled Fermi sea (with only the lower $\sigma=-$ band partially occupied up to $\varepsilon_F$) and the bosonic vacuum, $\ket{GS}=\ket{F}\otimes\ket{0}$---in general, $\ket{GS}$ will be dressed by virtual bosons and particle-hole excitations but that produces corrections that do not affect the basic argument. In that situation, adding a particle with quasimomentum $\bk$ ($\varepsilon_{\bk-}\le \varepsilon_F$) in the upper band ($\sigma=+$) will lead to a $(N+1)$-state with that particular $\bk$ being frozen-out since both bands have that $\bk$ occupied and therefore no transition is possible due to Pauli blocking. This immediately implies that if the resonant condition corresponds to a $\varepsilon_{\bk_r-}\le \varepsilon_F$ there is no polaritonic gap in the spectrum and therefore no topological anomalous edge states. However, if the re\-so\-nant condition corresponds to empty $\bm{k}$ states, the polariton gap, and the edge states, in principle still exist. 

Because the same cavity mode couples to electronic transitions at all momenta, a particle-hole
excitation at momentum $\bk$ can exchange a boson with an excitation at a
different momentum $\bk'$ so that different particle-hole sectors become coupled through the common bosonic mode. Integrating out the boson generates an effective
interaction between fermionic excitations.
This interaction is a consequence of treating the bosonic field as a
dynamical quantum degree of freedom. In the classical-drive limit, the field
is externally prescribed and cannot be exchanged between different
fermionic excitations. The many-body state can consequently remain a Slater
determinant constructed from Floquet single-particle states. Pauli exclusion
is still fully present in this description, but it acts within the
single-particle Floquet orbitals rather than generating additional
correlations between different electronic excitations. In a quantized
cavity, by contrast, the bosonic field belongs to the many-body Hilbert
space, and different particle-hole excitations can become correlated and
entangled through their coupling to the same cavity mode.

It is useful to distinguish this resonant regime from the off-resonant
limit. When the cavity frequency is sufficiently far from the electronic
transition energies, real matter-boson transitions are suppressed and the
bosonic degree of freedom can be integrated out perturbatively. A canonical
transformation or second-order perturbation theory then produces an
effective fermionic Hamiltonian with renormalized single-particle
parameters and, in general, boson-mediated interaction terms \cite{Eckhardt_QuantumFloquetEngineering_2022,Liu_CavitymediatedElectronelectronInteractions_2025}. Pauli
exclusion remains operative in this effective description, as in any
fermionic many-body problem, but it no longer acts by suppressing a
resonant polariton hybridization. The distinctive physics discussed here
therefore arises in the resonant regime, where the bosonic degree of freedom
must be retained explicitly and the polariton gap is controlled directly by
the availability of the corresponding matter-boson transitions.

There is yet another relevant difference between the single and the many particle cases, namely, the renormalization of the bosonic vacuum. Let us  assume, for the sake of the argument, that $\ket{GS}\sim\ket{F}\otimes\ket{\phi}$, where $\ket{\phi}$ is the boson state determined as the ground state of the effective bosonic Hamiltonian  $H_\mathrm{ph}=\langle F|H|F\rangle$ \cite{Eckhardt_QuantumFloquetEngineering_2022,Dmytruk_GaugeFixingStrongly_2021,Dmytruk_ControllingTopologicalPhases_2022}. Expanding up to second order in the dimensionless matter-boson coupling  $g$ (see Section \ref{sec:1dmodels} for specific models), one can show that quite generally
\begin{eqnarray}
\nonumber
H_\mathrm{ph}&\!\sim\!&\hbar\omega_c a^\dagger a+ g \left(J a+J^* a^\dagger\right)\\
&&+g^2\left(K a^\dagger a+ O a^{\dagger2}+O^* a^2\right)\,,
\end{eqnarray}
where the constants $J$, $K$ and $O$ are proportional to the number of fermions  $N_e$. Since $g$ is inversely proportional to the square root of the volume of the system, $g\sim\tilde{g}/\sqrt{V}$, the linear correction to the bare bosonic Hamiltonian scales as $N_e/\sqrt{V}$ while the quadratic correction is proportional to  the particle density $\rho=N_e/V$ \cite{Eckhardt_QuantumFloquetEngineering_2022}. Hence, it is clear that when the fermionic system contains a finite density of particles, the bosonic mode can be displaced or squeezed even in the thermodynamic limit. 
\section{Truncation of the boson Fock space: the natural frame \label{Sec:gaussian_transformation}}
The description of cavity-coupled quantum materials requires the simultaneous treatment of the electronic and bosonic degrees of freedom. Although the electronic Hilbert space can frequently be reduced to a manageable size, the boson Hilbert space remains infinite dimensional. In practice, one is therefore forced to truncate the boson sector.
The usefulness of such a truncation depends crucially on the basis in which the cavity mode is represented. In the original boson basis, due to the general presence of displacement and/or squeezing  effects, the ground state may contain a large number of virtual bosons, making any low-energy description inefficient. Here, we construct a boson basis in which the ground state contains the smallest possible number of residual excitations. More precisely, we introduce a unitary transformation $U$ such that, in terms of a new boson operator $b=U a U^\dagger$, the ground state of 
\begin{equation}
H\left(a,a^\dagger\right)=H\left(U^\dagger bU,U^\dagger b^\dagger U\right)\equiv\tilde{H}\left(b,b^\dagger\right)
\end{equation}
is such that $\langle b^\dagger b \rangle$ is minimal. Such an optimal basis can be identified by minimizing the leakage from the low-boson sector into the discarded Hilbert space. This viewpoint naturally leads to a variational criterion for displacement and squeezing transformations and provides a framework applicable to lattice models in any dimension. Displaced and squeezed boson states are widely used as mean-field descriptions of cavity-coupled systems \cite{Dmytruk_ControllingTopologicalPhases_2022,Eckhardt_QuantumFloquetEngineering_2022,Dmytruk_GaugeFixingStrongly_2021,Passetti_CavityLightMatterEntanglement_2023}. Here they only define the basis in which further bosons are retained. The strategy is similar in spirit to the optimal boson basis obtained from the reduced density matrix \cite{Zhang_1998}, with which it coincides when the boson state is Gaussian, and to other unitary transformations designed to make the truncation efficient at strong coupling \cite{Ashida_CavityQuantumElectrodynamics_2021}.

Let us consider a generic cavity-coupled Hamiltonian of the form
\begin{equation}
H=H^{\mathrm{el}}\left[X\right]+\hbar\omega_c\, a^\dagger a,
\label{eq:Hgeneral_append}
\end{equation}
where $X=a+a^\dagger$ denotes the dimensionless boson coordinate of the cavity mode. Note that circular polarization is not included in this family of Hamiltonians, but the extension to circularly polarized fields or multimode cavities is straightforward.
Different physical systems lead to a variety of boson dependencies of the electronic Hamiltonian, including the two cases to be discussed in the next section: a) Peierls phase model (PPM) 
\begin{equation}
H^{\mathrm{el}}=-\sum_{\la i,j\ra}t_{ij}e^{i g_{ij}X}c_i^\dagger c_j+\hc ,
\label{eq:Peierls}
\end{equation}
appropriate for photonic cavities, and b) phonon distortion model (PDM) 
\begin{equation}
H^{\mathrm{el}}=H_0+g X O ,
\label{eq:distortion}
\end{equation}
where $O$ is a fermionic operator. We restrict ourselves to the search for $U$ in the Gaussian manifold, 
$U = D(\alpha) S(\zeta)$,
where $D(\alpha)$ is the displacement operator 
\begin{equation}
D(\alpha)=\exp\left[\alpha a^\dagger-\alpha^* a\right],
\end{equation}
and $S(\zeta)$ is the squeezing operator 
\begin{equation}
S(\zeta)=\exp\left[\frac12 \left(\zeta^*a^2-\zeta a^{\dagger2}\right)\right]\,,
\end{equation}
where $\zeta= -s e^{i\vartheta}$ and $s\geq 0$ is the squeezing magnitude.
The transformed boson operator is then 
\begin{equation}
b=\cosh(s)\,(a-\alpha)-e^{i\vartheta}\sinh(s)\,\left(a^\dagger-\alpha^*\right)\,,
\label{eq:b_transf}
\end{equation}
and the inverse transformation 
\begin{equation}
a=\cosh (s)\, b+e^{i\vartheta}\sinh( s)\, b^\dagger+\alpha\,.
\label{eq:a_transf}
\end{equation}
The vacuum of $b$ is the squeezed coherent state $\ket{0}_b=U|0\rangle$, with $_b\langle 0|a|0\rangle_b=\alpha$; the sign in $\zeta$ is chosen so that, for $\vartheta=0$, $s>0$ stretches the coordinate $X=a+a^\dagger$.
In fact, the boson $a$ coordinate becomes
\begin{eqnarray}
\nonumber
X&\!=\!&\left(\cosh(s) +e^{-i \vartheta}\sinh(s)\right)b+\left(\cosh(s) +e^{i \vartheta}\sinh(s)\right)b^\dagger \\
&&+ 2 \operatorname{Re}\alpha\,.
\label{eq:Xtransformed}
\end{eqnarray}
The purpose of the Gaussian transformation is not to approximate the
ground state directly, but rather to construct a boson basis in which
the exact many-body ground state admits the most compact representation. 
The exact ground state may be expanded as
\begin{equation}
|\psi_0\rangle
=\sum_{n_b=0}^{\infty}
|\Psi^{(n_b)}(\alpha,\zeta)\rangle
\otimes |n_b\rangle\,,
\end{equation}
where $|\Psi^{(n_b)}(\alpha,\zeta)\rangle$ involves the fermionic variables and $|n_b\rangle$ denotes the Fock states of the transformed bosons. Assuming that the final numerical calculation retains only bosonic sectors up to $n_b^\mathrm{max}$, the optimal Gaussian basis is then defined as the one minimizing the  weight of the exact ground state outside the retained Hilbert space. Let
$P=\sum_{n_b=0}^{n_b^\mathrm{max}} P_{n_b}$ be the projector onto the retained boson sectors, and define $Q=1-P$. The exact ground state may be decomposed as
\begin{equation}
|\psi_0\rangle = |\Psi_{\rm trunc}\rangle+|\delta\psi\rangle,
\end{equation}
where $|\Psi_{\rm trunc}\rangle=P|\psi_0\rangle$, and $|\delta\psi\rangle=Q|\psi_0\rangle$. Then we have that 
\begin{eqnarray}
||\delta\psi||^2&=&\langle \psi_0|Q|\psi_0\rangle=\sum_{n_b>n_b^\mathrm{max}} w_{n_b}\,,\\
\nonumber
&\leq& \sum_{n_b>n_b^\mathrm{max}} \frac{n_b\, w_{n_b}}{n_b^\mathrm{max}+1}\leq \frac{\langle b^\dagger b\rangle}{n_b^\mathrm{max}+1}\,,
\end{eqnarray}
with $w_n=\langle\psi_0|P_n|\psi_0\rangle$ and $\langle b^\dagger b\rangle=\sum_{n_b} n_b w_{n_b}$. It is then clear that the leakage outside the truncated space is minimized by making $\langle b^\dagger b\rangle$ as small as possible.  Interestingly, this minimization of $\langle b^\dagger b\rangle$ can be entirely written in terms of the first and second moments of the original boson in the ground state, namely $\langle a\rangle$, $\langle \delta a^\dagger \delta a \rangle$ and $\langle \delta a \delta a \rangle$ with $\delta a=a-\langle a\rangle$ (see Appendix \ref{Sec:gaussian_transf} for details) which can be numerically implemented in an iterative way.  The optimal choice corresponds to 
\begin{eqnarray}
\alpha=\langle a\rangle\,,\quad  \vartheta=\arg \langle \delta a \delta a \rangle\,,\quad \tanh 2 s=\frac{2|\langle \delta a \delta a \rangle|}{2\langle \delta a^\dagger \delta a \rangle+1}\,,   
\end{eqnarray}
which is also the unique frame that guarantees that $\langle b\rangle=0$ and $\langle bb\rangle=0$. In that frame, hereafter referred to as the natural frame, we have 
\begin{equation}
\langle b^\dagger b\rangle_\mathrm{min}=\sqrt{\left(\langle \delta a^\dagger \delta a \rangle+\frac12\right)^2-|\langle \delta a \delta a \rangle|^2}-\frac12\,.   
\label{eq:N_min}
\end{equation}
Notice that this is the minimum possible value for $\langle b^\dagger b\rangle$. Once the minimum value is reached, the only remaining way to reduce the truncation error is by increasing $n_b^\mathrm{max}$. However, depending on the particular problem at hand, it might turn out that $\langle b^\dagger b\rangle_\mathrm{min}\ll1$ and so only a few $b$ bosons are needed to properly describe some relevant physical quantities. This is the case for the $1$D systems analyzed in this work. 

While the method presented above is the approach that we implemented in our numerical calculations, it is instructive to present an alternative approach, equivalent in the perturbative regime or large enough systems, that gives more explicit expressions and a better grasp of the physical content of the transformation. For that purpose we use that 
\begin{equation}
|\delta\psi\rangle
=(E_0-QHQ)^{-1}\,QHP\,
|\psi_0\rangle.
\end{equation}
The truncation error is then governed by the coupling $QHP$ between the retained and discarded sectors, weighted by the resolvent $(E_0-QHQ)^{-1}$. In the systems of interest, the bosonic energy scale is large compared with the residual couplings, so that the discarded sectors are separated from $E_0$ by a gap
$\Delta \gtrsim \hbar\omega_c$ and
$\||\delta\psi\rangle\| \lesssim \|QHP\|/\Delta$. 
The resolvent then acts as a smooth suppression factor, and the optimal Gaussian basis is the one minimizing the residual coupling $QHP$.
The Hamiltonian can be written in normal-ordered form,
\begin{equation}
\tilde{H} = \sum_{m,n=0}^\infty\mathcal{H}_{mn}\,b^{\dagger m}b^n\,,
\end{equation}
where the operators $\mathcal{H}_{mn}$ act exclusively on the fermionic Hilbert space. It is also convenient to introduce $H_{mn}=\langle m|\tilde{H}|n\rangle=\sum_{j=0}^{\mathrm{min}(n,m)}\mathcal{H}_{m-j,n-j}\sqrt{n!m!}/j!$. If, for example, only the $0$-boson sector is retained, the coupling operator $QHP$ contains terms such as
\begin{equation}
H_{10}, \qquad H_{20}, \qquad H_{30},\qquad 
\dots,
\end{equation}
which connect the retained subspace to states with one or more bosons.  The ideal optimization corresponds to minimizing  $QHP$, that acts on the full fermionic Hilbert space and hence cannot be minimized exactly. 
A simple way to fix the Gaussian parameters is to consider the product state $|\Phi\rangle\otimes U(\alpha,\zeta)|0\rangle$ and require its energy, $E_{00}(\alpha,\zeta)=\langle\Phi|H_{00}|\Phi\rangle$, to be stationary with respect to $|\Phi\rangle$, $\alpha$ and $\zeta$. Stationarity with respect to $|\Phi\rangle$ gives 
\begin{equation}
H_{00}|\Phi\rangle=E_{00}|\Phi\rangle,
\end{equation}
while stationarity with respect to $\alpha$ and $\zeta$ gives 
\begin{equation}
\langle\Phi|H_{10}|\Phi\rangle=0\,,\qquad \langle\Phi|H_{20}|\Phi\rangle=0\,.
\label{eq:Hnm_condition}
\end{equation}
Since $H_{00}$ depends on the frame, the three conditions are solved self-consistently. We refer to the resulting basis as the frozen frame. We use this product state only to select the boson basis: the transformation to $\tilde H$ is exact, and approximations enter only through the subsequent truncation.

These conditions remove, on average, the one-boson and two-boson components of the residual coupling---using perturbation theory it is easy to show that both equations above are proportional, in leading order,  to $\langle b\rangle$ and $\langle bb\rangle$, respectively, in agreement with the minimization criteria of $\la b^\dagger b\ra$ discussed above.  
For a given $|\Phi\rangle$, Eq.~\eqref{eq:Hnm_condition} is the condition that the energy of the product state $|\Phi\rangle\otimes\ket{0}_b$ be stationary with respect to $\alpha$ and $\zeta$. We emphasize, however, that this state is used only to select the boson basis: the conditions do not minimize the ground-state energy of the truncated Hamiltonian when further boson sectors are retained, nor the leakage out of them.

Physically, they seek to suppress the average leakage generated by the fermionic state expected to dominate the low-energy physics.
It should also be emphasized that no theorem guarantees that vanishing expectation values imply an optimal truncation, but they constitute a physically motivated criterion. In any case, even if not optimal, the unitary transformation is done exactly so one can still keep several $b$ bosons if needed---in fact, retaining at least the one-boson sector is crucial to capture the polariton physics.

For a Hamiltonian as in Eq. \eqref{eq:Hgeneral_append},  and since we have that 
\begin{eqnarray}
\nonumber
a^\dagger a&=& \cosh(2s) b^\dagger b+\frac{1}{2}\sinh(2s)(e^{i\vartheta}b^{\dagger2}+e^{-i\vartheta}b^2)\\
 \nonumber
 &&+ (\alpha\cosh(s) +e^{i\vartheta}\alpha^*\sinh(s))b^\dagger\\
 \nonumber
 &&+ (\alpha^*\cosh(s) +e^{-i\vartheta}\alpha\sinh(s))b\\
 &&+\sinh^2(s)+|\alpha|^2\,,
 \label{eq:a*_a_trasnformation}
\end{eqnarray}
Eq. \eqref{eq:Hnm_condition} becomes, 
\begin{eqnarray}
\nonumber
\langle\Phi|\mathcal{H}_{10}^\mathrm{el}|\Phi\rangle&=&-\hbar\omega_c(\alpha\cosh(s) +e^{i\vartheta}\alpha^*\sinh(s))\,,\\
\langle\Phi|\mathcal{H}_{20}^\mathrm{el}|\Phi\rangle&=&-\frac{\hbar\omega_c}{2}e^{i\vartheta}\sinh(2s)\,.
\label{eq:Hnm_condition2}
\end{eqnarray}
Defining the effective bosonic Hamiltonian as $H_{\mathrm{eff}}^{\mathrm{bos}}=\langle\Phi|\tilde{H}|\Phi\rangle$, and once the parameters $\alpha$ and $\zeta$ are determined, the effective energy of the $b$ boson is given by
\begin{equation}
\hbar\Omega=\langle\Phi|\mathcal{H}_{11}^\mathrm{el}|\Phi\rangle+\hbar\omega_c\cosh(2s)\,.
\label{eq:SingleModeOmega}
\end{equation}
For the models introduced in Sec.~\ref{sec:1dmodels}, $\la a\ra$ and $\la \delta a\delta a\ra$ are real
which restricts the squeezing phase to $\vartheta=0$ or $\pi$ (see Appendix~\ref{Sec:gaussian_transf}).  Therefore, the squeezing can be parameterized using a single real parameter:
\begin{equation}
    r=\left\{ 
        \begin{array}{cc} 
        s ,\quad \vartheta=0\\
       -s,\quad \vartheta=\pi  
    \end{array} 
    \right. \,. 
\end{equation}
With this definition,  $\zeta\rightarrow- r$, $\cosh(s)\rightarrow\cosh(r)$, and $e^{i\vartheta}\sinh(s)\rightarrow\sinh(r)$. 
\section{Two case studies in 1D systems} \label{sec:1dmodels}
In this section, we analyze two 1D models that show the opening of a polaritonic gap in the bulk spectrum but that have different associated edge state physics. In both cases the uncoupled fermionic systems correspond to a Su–Schrieffer–Heeger (SSH) chain with $2N$ sites and nearest-neighbor hopping matrix elements $t_1$ and $t_2$, namely,
\begin{equation}
H_{\rm SSH}(t_1,t_2) = -\sum_{j=1}^{2N-1}\left(t_j\, c^\dagger_{j+1} c_j + {\rm h.c.}\right),
\label{eq:SSH}
\end{equation}
where 
\begin{equation}
t_j=
\begin{cases}
t_1,& j\ {\rm odd},\\
t_2,& j\ {\rm even}.
\end{cases}
\end{equation}
For periodic boundary conditions this Hamiltonian has two bands, $\varepsilon_{k\pm}=\pm\sqrt{t_1^2+t_2^2+2 t_1t_2\cos kd}$ with $d$ the lattice constant (unit-cell length) and $k=2\pi m/Nd$ with $m=0,1,\dots,N-1$. In an open system, there are two zero-energy edge modes whenever $|t_1|<|t_2|$ (assuming $t_1$ is the hopping from the edge sites).
\begin{figure}[t]
    \centering
    (a)~\includegraphics[width=0.45\textwidth, valign=t]{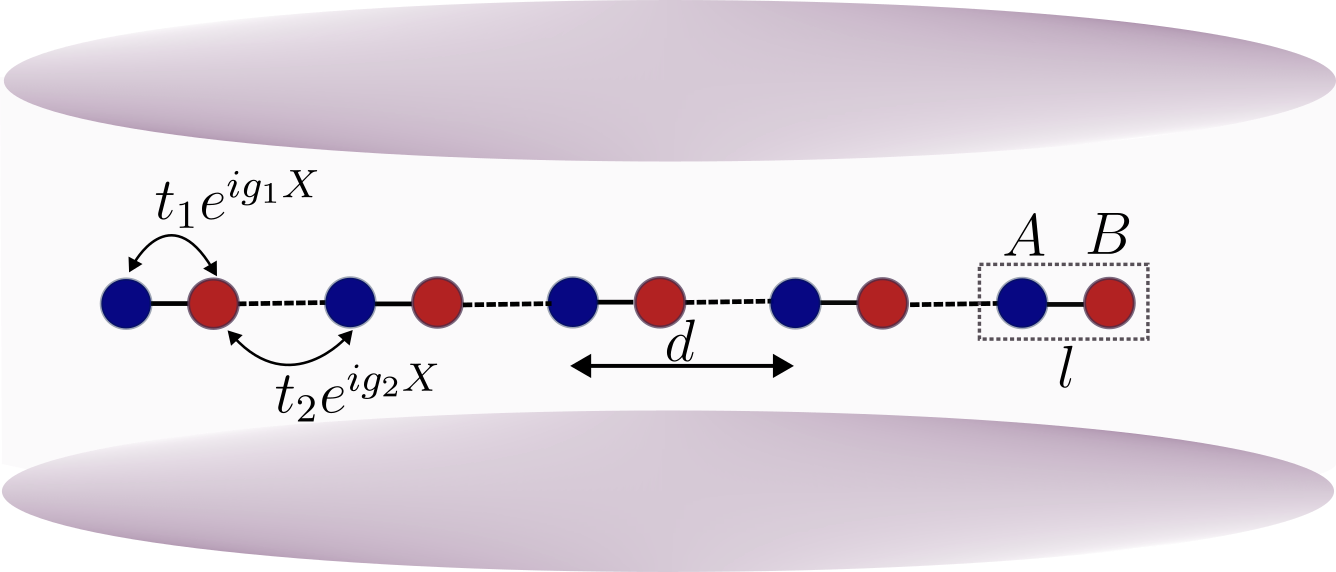}
    
    \vspace{0.8cm} 
    
    (b)~\includegraphics[width=0.45\textwidth, valign=t]{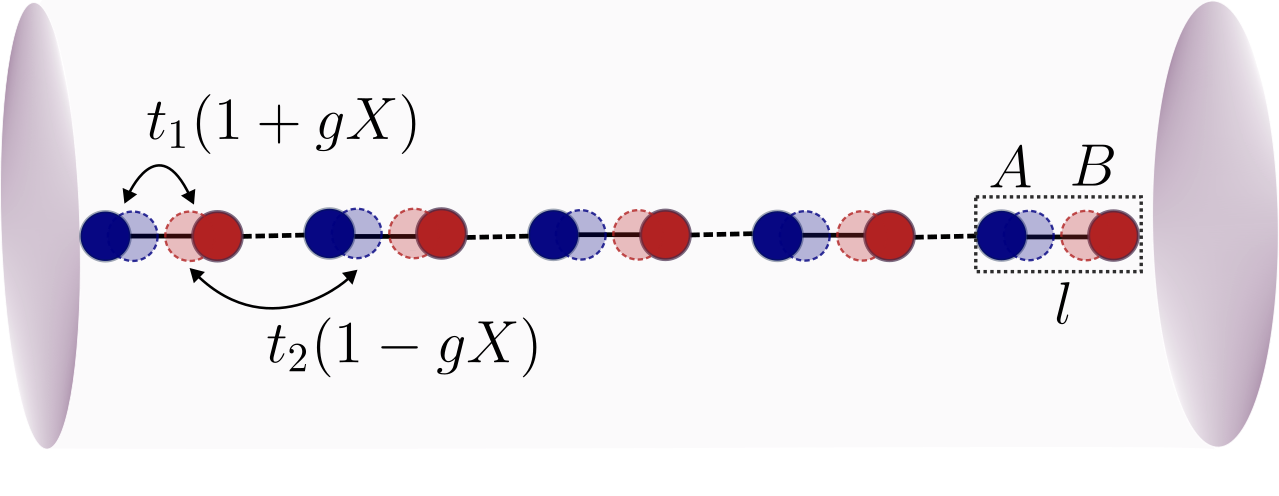}
    
    \caption{Schematic representation of the two models considered. (a) Peierls phase model: an SSH chain with alternating hoppings $t_1$ and $t_2$, embedded in an optical cavity and coupled to a single photon mode of frequency $\omega_c$ through a Peierls phase. (b) Phonon distortion model: the same chain coupled to a single phonon mode of frequency $\omega_c$ that modulates the hoppings with alternating sign. The dotted box indicates the unit cell $l$, with sites $A$ and $B$, and $d$ is the lattice constant.}
    \label{fig:scheme}
\end{figure}

For the coupling to the cavity mode, we consider two physically different realizations: (\textit{i})  a coupling to a linearly polarized photonic mode described using the Peierls substitution and incorporated in the tight-binding description as a Peierls phase in the hopping matrix element, $t_j[X]=t_j\exp(ig_j X)$ \cite{Dmytruk_GaugeFixingStrongly_2021,Li_ElectromagneticCouplingTightbinding_2020}, and (\textit{ii}) a coupling to a phononic mode describing a Peierls distortion, such that $t_j[X]=t_j (1-(-1)^jg_j\,X)$. In both cases $g_j=\tilde{g}_j/\sqrt{N}$, so that the thermodynamic limit is properly handled.
Here, the couplings $g_j$ satisfy
\begin{equation}
g_j=
\begin{cases}
g_1,& j\ {\rm odd},\\
g_2,& j\ {\rm even}.
\end{cases}
\end{equation}
\textit{Peierls phase model (PPM).---} Figure~\ref{fig:scheme}(a) shows a schematic representation of the system described by the Hamiltonian 
\begin{equation}
H =H_{\mathrm{SSH}}(t_1[X],t_2[X])+\hbar\omega_c a^\dagger a\,,
\end{equation}
where $X=a+a^\dagger$. As shown in detail in Appendix \ref{Sec:Gaussian_specific}, the frozen frame conditions discussed above for the Gaussian transformation are given in this case by
\begin{equation}
\alpha=0\,,\qquad \Omega^2=\omega_c^2+4\,\omega_c\Omega \frac{\partial E_{00}^\mathrm{SSH}}{\partial\hbar\omega_c}\,,
\label{eq:FinalCaseA}
\end{equation}
where $\Omega=\omega_c e^{-2r}$, and the reference GS $\ket{\Phi}$  satisfies $ \Hcal_{00}^\mathrm{SSH}\ket{\Phi}=E_{00}^\mathrm{SSH}\ket{\Phi}$. Here $\Hcal_{00}^\mathrm{SSH}$ corresponds to the original SSH chain but with renormalized hoppings, $t_j\rightarrow t_j e^{-g_j^2\omega_c/2\Omega}$. The renormalization of the boson frequency is due to the diamagnetic response of the fermion system (see Appendices~\ref{Sec:Gaussian_specific} and \ref{Sec:Green_append}). If $2N\gg1$ we can use $\varepsilon_{k-}$ and a  Fermi sea GS to estimate the energy derivative as the dominant contribution to $E_{00}^\mathrm{SSH}$ comes from the bulk states. Taking into account that $g_j= \tilde{g}_j/\sqrt{N}$ to drop the exponential factors one gets  
\begin{eqnarray}
\nonumber
\Omega^2-\omega_c^2\sim
\frac{2\,\tilde{g}_1^2\omega_c}{\pi\hbar}
\int_{0}^{\rho\pi}\frac{t_1^2+\xi\, t_2^2+t_1t_2(1+\xi)\cos x}{\sqrt{t_1^2+t_2^2+2t_1^{}t_2^{}\cos x}}dx\,,\\
\label{eq:FinalCaseA_approx}
\end{eqnarray}
where $\xi=\tilde{g}_2^2/\tilde{g}_1^2$,  $\rho$ is the number of particles per unit cell (we assumed $\rho\leq1$ for simplicity). For $g_1=g_2$ one has $\Omega^2=\omega_c^2-\frac{2\omega_c\tilde g^2}{\hbar}\,\frac{E^{\rm SSH}_{00}}{N}>\omega_c^2$. Note that Eq.~\eqref{eq:FinalCaseA_approx}  leads to a finite renormalization of the boson frequency even in the thermodynamic limit \cite{Dmytruk_GaugeFixingStrongly_2021,Dmytruk_ControllingTopologicalPhases_2022,Eckhardt_QuantumFloquetEngineering_2022}.
We emphasize again that the Gaussian transformation is carried out exactly and not as a variational approach to obtain the ground state wavefunction, as in  Ref. \cite{Dmytruk_GaugeFixingStrongly_2021} for instance. In terms of the $b$ photons, the exact Hamiltonian takes the form
\begin{eqnarray}
\nonumber
\tilde{H}&=&-\sum_j t_j \left(e^{ig_j^\mathrm{eff} (b+b^\dagger)}c_{j+1}^\dagger c_j+\hc\right)\\
\nonumber
&&+\hbar\frac{(\omega_c^2+\Omega^2)}{2\Omega}b^\dagger b+\hbar\frac{(\omega_c^2-\Omega^2)}{4\Omega}(b^2+b^{\dagger2})\\
&&+\hbar\frac{(\omega_c^2+\Omega^2)}{4\Omega}-\frac{\hbar\omega_c}{2}
\end{eqnarray}
with $g_j^\mathrm{eff}=g_j\sqrt{\omega_c/\Omega}$---note that $|g_j^\mathrm{eff}|\leq |g_j|$. Once the optimal basis is found, the calculation of the light-matter properties needs to be done retaining as many $b$ bosons as necessary to capture the relevant physics.

\textit{Phonon distortion model (PDM).---} The Hamiltonian in this case is given by
\begin{equation}
H=H_\mathrm{SSH}(t_1,t_2)+g(a+a^\dagger)H_\mathrm{SSH}(t_1,-t_2)+\hbar\omega_c a^\dagger a\,,
\label{eq:CaseB}
\end{equation}
where $g=g_1=g_2$. Unlike the Peierls coupling discussed above, the fermion-boson coupling here is linear in the phonon coordinate. Therefore, when written in terms of the $b$ bosons, $\Hcal_{20}^\mathrm{el}\equiv0$ and  Eq.~\eqref{eq:Hnm_condition2} (frozen frame) requires $r=0$---squeezing can only arise indirectly through virtual fermionic excitations which are taken into account by the self-consistent treatment done (numerically) in the natural frame. Hence, within the frozen frame approximation, only a displacement is needed (to the lowest order) and we have
\begin{eqnarray}
\nonumber
\tilde{H}&=&
H_\mathrm{SSH}(\tilde{t}_1,\tilde{t}_2)+
g(b+b^\dagger)H_\mathrm{SSH}(t_1,-t_2)\\
&&+\hbar\omega_c b^\dagger b+\hbar\omega_c (\alpha^* b+\alpha b^\dagger)+\hbar\omega_c|\alpha|^2.
\label{eq:HUCaseB}
\end{eqnarray}
with $\tilde{t}_1=t_1(1+2g\operatorname{Re}\alpha)$ and $\tilde{t}_2=t_2(1-2g\operatorname{Re}\alpha)$, so that (cf.  Eq.~\eqref{eq:Hnm_condition2})
\begin{equation}
g \langle \Phi|H_\mathrm{SSH}(t_1,-t_2)|\Phi\rangle
=-\hbar\omega_c \alpha\,,
\end{equation}
from where it is clear that $\alpha\in \mathbb{R}$. If we take $|\Phi\rangle$ to satisfy $H_{00}|\Phi\rangle=E_{00}|\Phi\rangle$ with $H_{00}=H_\mathrm{SSH}(\tilde{t}_1,\tilde{t}_2)+\hbar\omega_c|\alpha|^2$, then the above condition reduces to 
\begin{equation}
\frac{\partial E_{00}}{\partial \alpha}=0\,.
\label{eq:condition_linear}
\end{equation}
In the large $N$ limit as before, this becomes
\begin{eqnarray}
\nonumber
g\alpha &=&\frac{\tilde{g}^2}{\pi\hbar\omega_c}\int_0^{\rho\pi}\frac{-4 g\alpha t_1 t_2\cos (x)+2 g\alpha  
   (t_1^2+t_2^2)+t_1^2-t_2^2}{ \sqrt{\tilde{t}_1^2+\tilde{t}_2^2+2 \tilde{t}_1 \tilde{t}_2 \cos (x)}}\,dx\\
\end{eqnarray}
with $g=\tilde{g}/\sqrt{N}$. Hence, $g\alpha$ remains finite in the thermodynamic limit while $\alpha\sim\sqrt{N}$: there is a condensation of the bosonic mode which, contrary to the PPM, is not prohibited by gauge invariance (no superradiance transition) \cite{Nataf_NogoTheoremSuperradiant_2010,Andolina_CavityQuantumElectrodynamics_2019}. For $\tilde{g}\ll 1$, to leading order in $\tilde{g}$ we have 
\begin{equation}
g\alpha =\frac{2\tilde{g}^2}{\pi\hbar\omega_c}\,(t_1-t_2)\,
\mathrm{sgn}(t_1+t_2)\,
F\!\left(\frac{\pi\rho}{2},\frac{4t_1t_2}{(t_1+t_2)^2}\right),
\end{equation}
where $F(\phi,m)$ is the incomplete elliptic integral of the first kind.
\section{Spectral properties: polariton gaps and edge polariton modes}
The coupling between the fermions and the boson mode adds new features to the corresponding spectral densities. Below we analyze them for the two models introduced above and discuss the emergence of a polariton gap in both of them and of polariton edge modes in the PDM. We also show that the latter manifest as an additional peak in the boson spectral density. 
\subsection{Single particle spectral function}
The retarded single particle Green function is defined as
\begin{equation}
G_{\mu\nu}^{R}(t)=-i\theta(t)\langle GS|\left\{c_\mu(t),c_\nu^\dagger(0)\right\}|GS\rangle\,,
\end{equation}
which, using the Lehmann representation, can be written as the sum of the particle-addition and particle-removal contributions,
\begin{equation}
G_{\mu\nu}^{R}(\ve)=G_{\mu\nu}^{(+)}(\ve)+G_{\mu\nu}^{(-)}(\ve)\,,
\end{equation}
with
\begin{equation}
G_{\mu\nu}^{(+)}(\ve)=\langle GS|c_\mu\frac{1}{\ve+\ci\eta-(H-E_{GS})}c_\nu^\dagger|GS\rangle\,,
\label{eq:G+general}
\end{equation}
and
\begin{equation}
G_{\mu\nu}^{(-)}(\ve)=\langle GS|c_\nu^\dagger\frac{1}{\ve+\ci\eta+(H-E_{GS})}c_\mu|GS\rangle\, .
\label{eq:G-general}
\end{equation}
The indexes $\mu$ and $\nu$ label single particle states in an arbitrary basis. We calculate the local single particle spectral density, $A_j(\ve)=-\frac{1}{\pi}\mathrm{Im}G^R_{jj}(\ve)$ in the site basis ($c_\mu\rightarrow c_j$) using exact diagonalization (ED) with the Lanczos method \cite{Weinberg_QuSpinPythonPackage_2017,Weinberg_QuSpinPythonPackage_2019}. While ED is only applicable to relatively small systems, it serves as a benchmark for the approximate calculation, more suitable for larger systems, that we introduce in Section \ref{Sec:Green_natural}. 

\begin{figure}[t]
    \centering    \includegraphics[width=\columnwidth]{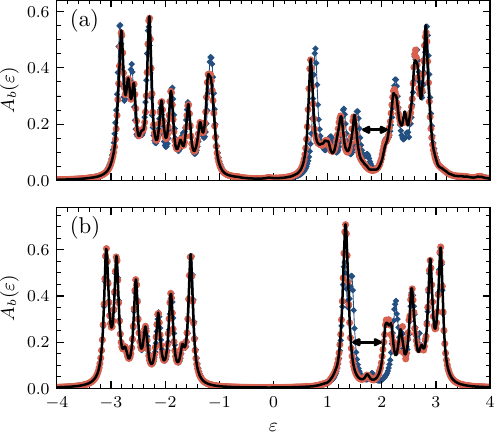}
     \caption{Bulk spectral density, $A_b(\varepsilon) = [A_{11}(\varepsilon) + A_{12}(\varepsilon)]/2$, for a chain with $N=11$ unit cells and $N_e=5$ fermions: (a) Peierls phase model with $g_j=0.4$ and $\hbar\omega_c=3.0$; (b) phonon distortion model with $g=0.2$ and $\hbar\omega_c=3.7$. Blue diamonds and orange circles correspond to calculations in the original boson basis with two- and four-boson cutoffs, respectively, while the black line corresponds to a calculation in the transformed basis with two-boson cutoff. Both models show the opening of a polariton gap (double arrows) near $\hbar\Omega/2$,  where $\hbar\Omega$ is the energy of the dressed cavity boson, given by the position of the main peak of the boson spectral function $B(\varepsilon)$ [Eq.~\eqref{eq:DR_general}], which yields $\hbar\Omega/2 \simeq 1.96$ and $1.79$ for (a) and (b), respectively. The rest of the parameters are: $t_1=1.0$ and $t_2=2.0$.}
    \label{fig:A_bulk_gap+effect_transf}
\end{figure}

Figure \ref{fig:A_bulk_gap+effect_transf} shows the bulk spectral densities for the two $1$D models introduced in the previous section with $N=11$ and $N_e=5$. Here, $A_b(\ve)$ corresponds to bulk sites, namely, to the average of $A_j(\ve)$ for the two non-equivalent sites of the central unit cell ($j=11,12$). Note that a clear polariton gap opens up near $\ve\sim\hbar\Omega/2$ in both cases (indicated by double arrows). For the sake of comparison, we include the calculations done in the original boson basis ($a$, $a^\dagger$), with two- and four-boson cutoffs (blue diamonds and orange circles, respectively), and in the transformed basis ($b$, $b^\dagger$) after optimization with a two-boson cutoff (black line). It is apparent from the figure that, after the Gaussian transformation is carried out, keeping only two bosons is good enough to correctly describe the spectral density, thus significantly reducing the cost of the numerics. We use the optimized boson basis in what follows. It is worth noticing that for weak coupling even a single-boson cutoff in the transformed basis might suffice, the minimum cutoff to capture the polariton gap opening which is entirely due to fermion-boson mixing, since most of the bosons in the original basis correspond to virtual bosons that provide the squeezing/displacement already captured by the Gaussian transformation.

\begin{figure}[t]
    \centering
    \includegraphics[width=\columnwidth]{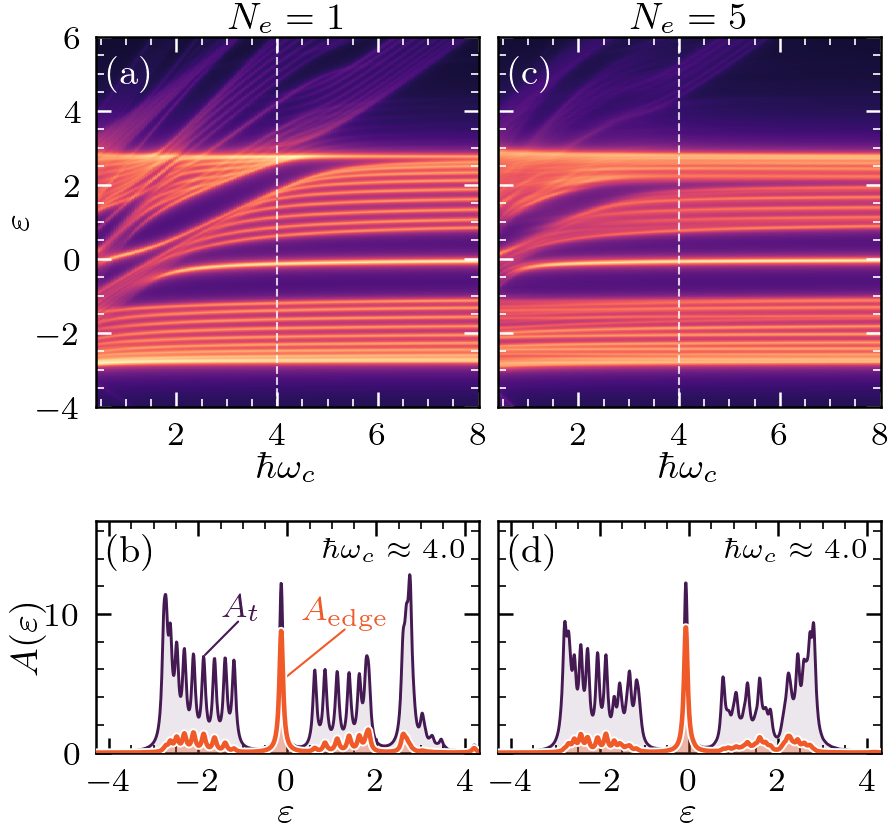}
    \caption{Top panels: Total spectral density, $A_t(\ve)$, as a function of the bare cavity energy $\hbar\omega_c$ for the Peierls phase model with $N_e=1$  (left panels) and $N_e=5$ (right panels) and the rest of the parameters as in Fig. \ref{fig:A_bulk_gap+effect_transf}(a). Bottom panels: energy dependence of $A_t(\ve)$ and of the spectral density on the first and last unit cells of the chain, $A_{\rm edge}(\ve)$, for $\hbar\omega_c\approx 4.0$. Note the opening of the polariton gap in the upper band in both top panels but that for $N_e=5$ it closes roughly when $\hbar\Omega\gtrsim 2|E_\mathrm{F}|=4.54$. No polariton edge mode is present in this case. Since the SSH chain is in the non trivial phase the usual zero energy mode appears near $\ve=0$.}
    \label{fig:A_edge_gap+effect_filling_Peierls_distortion}
\end{figure}

\begin{figure}[t]
    \centering
    \includegraphics[width=\columnwidth]{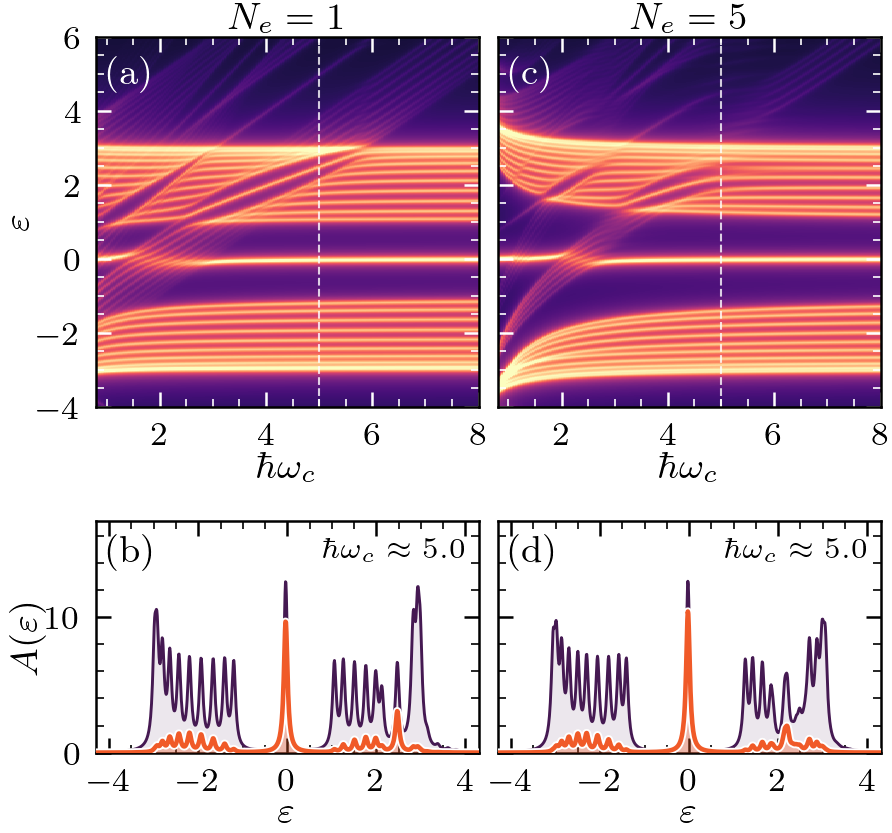}
    \caption{Same as the previous figure but for the phonon distortion model, with the rest of the parameters as in Fig.~\ref{fig:A_bulk_gap+effect_transf}(b) and $\hbar\omega_c\approx 5.0$ in the bottom panels. Note that here a polariton edge mode does appear inside the polariton gap and that, for $N_e=5$, it merges into the continuum when the gap closes, roughly when $\hbar\Omega\gtrsim 2|E_\mathrm{F}|\simeq 5.0$, before reaching the top of the band. In (d) the edge mode is still visible, just before the gap closes.}
    \label{fig:A_edge_gap+effect_filling_Peierls_phase}
\end{figure}

Although both models show a polariton gap in the single particle bulk spectrum, they present quite different edge physics as only the phonon distortion leads to the appearance of a polariton edge state \cite{dallagoFloquetTopologicalTransitions2015,Perez-Gonzalez_QuantumOriginAnomalous_2024}---already seen in Fig.~\ref{fig:A_bulk_gap+effect_transf}(b) as a small peak inside the gap due to finite size effects. This polariton edge mode is present even if the SSH chain is in its trivial phase (not shown) in agreement with the Floquet result \cite{dallagoFloquetTopologicalTransitions2015}. To better illustrate this difference, Figs. \ref{fig:A_edge_gap+effect_filling_Peierls_distortion} and \ref{fig:A_edge_gap+effect_filling_Peierls_phase} show a color map of the total spectral density, $A_t(\ve)=\sum_j A_j(\ve)$, as a function of the bare cavity energy $\hbar\omega_c$. Left panels correspond to $N_e=1$  and the right ones to $N_e=5$. The bottom panels show $A_t(\ve)$ for  a value of the bare cavity energy indicated with a vertical dashed line in the upper panels. The local spectral density on the first and last unit cells of the chain, $A_{\rm edge}(\varepsilon)=\mathcal{A}^c_1(\varepsilon)+\mathcal{A}^c_N(\varepsilon)$,
with $\mathcal{A}^c_l(\varepsilon)=A_{lA}(\varepsilon)+A_{lB}(\varepsilon)$
the spectral density of the $l$-th unit cell, is also included to explicitly
show the presence of the polariton edge state. Here we kept, for simplicity, $n_\mathrm{max}=2$ for all values of the cavity frequency so that the lower frequency region ($\hbar\omega_c\lesssim 1.5$) is less accurate but not relevant for our purpose.

For the single electron case, the gap opening and the presence of polariton edge states agree with previous studies in cavities \cite{Perez-Gonzalez_QuantumOriginAnomalous_2024} and in Floquet systems \cite{dallagoFloquetTopologicalTransitions2015}. In contrast to the Floquet case, as mentioned before, the gap opens up only in the upper band due to the presence of a vacuum state in the cavity setup.   
The effect of the Fermi sea and the Pauli blocking is clearly seen in the right panels of Figs. \ref{fig:A_edge_gap+effect_filling_Peierls_distortion} and \ref{fig:A_edge_gap+effect_filling_Peierls_phase},  where the polariton gap closes when $\hbar\Omega\gtrsim 2|E_\mathrm{F}|$ and, in the PDM, the polariton edge mode merges into the continuum. That is, the gap closes before it reaches the band edge, in sharp contrast to the single particle case. 

The presence of (anomalous or resonant) polariton edge modes is a property of the single particle system and not necessarily of the many body one. In fact, polariton edge states are high energy excitations of the many body system. From the point of view of the characterization of the topology of the hybrid system this means one should be careful when using markers based on single particle properties. For purely fermionic systems, topological markers, such as the Zak phase or the Chern number, are calculated (in the non-interacting case) as a sum of some given quantities over all available $\bm{k}$ points in the Brillouin zone. This is usually associated with a `filled' Fermi sea of (non-interacting) fermions (when interactions are present the associated markers are more involved \cite{PeraltaGavensky2023a}). 
Here, on the other hand, the filling of the fermionic states is crucial and the topological polariton modes only survive if the lower-band states resonant with the added particle are empty. In other words, they only survive in the sector where the single-particle physics dominates.
While this is a rather simple observation, it shows that one cannot expect any low energy manifestation (linear transport for instance) in the cavity setup of the equivalent of the anomalous edge modes in Floquet systems \cite{FoaTorres2014}. Off-resonant polariton modes, that appear at the central zone gap and can be described by an effective fermionic Hamiltonian, are not subject to this restriction. We emphasize once again that while we described this effect using two specific $1$D models, the argument is completely general, valid in higher dimensions, and, in particular, for $2$D systems such as graphene (see Sec. \ref{2Dsys}). 

\begin{figure}[t]
    \centering
    \includegraphics[width=0.9\columnwidth]{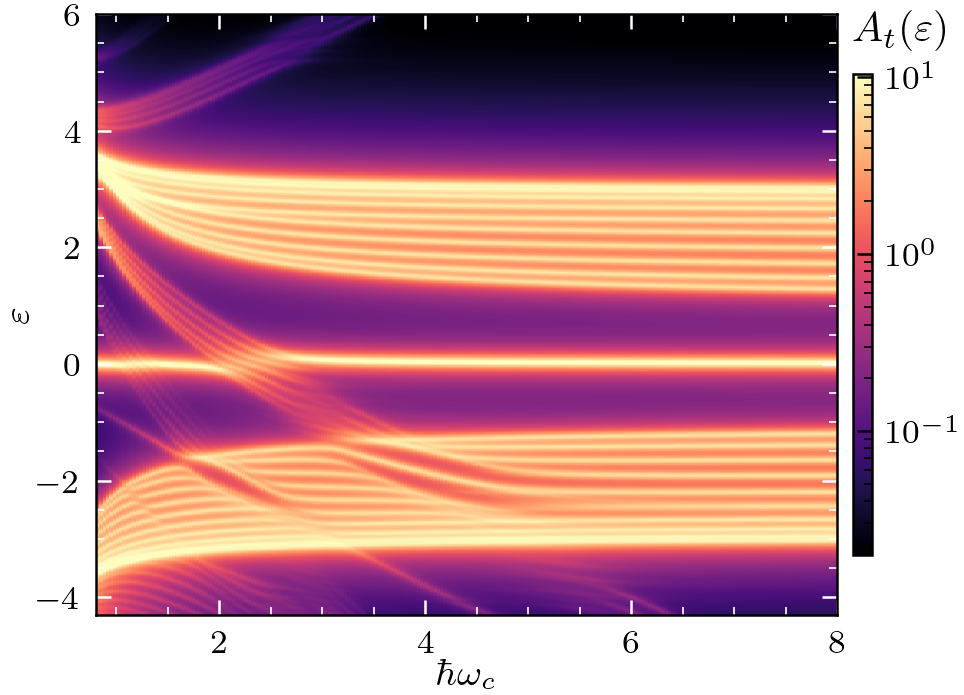}
    \caption{Total spectral density $A_t(\varepsilon)$ as a function of the bare cavity energy $\hbar\omega_c$ for the phonon distortion model with $N=11$ and $N_e=17$, and the rest of the parameters as in Fig. \ref{fig:A_bulk_gap+effect_transf}(b). In this case, the polariton gap and the associated edge modes now appear in the lower band (hole states), and the gap closes before reaching the bottom of the band. The color scale is logarithmic.}
    \label{fig:A_hole_Peierls_distortion}
\end{figure}

A complementary effect occurs when the upper band is partially filled. Figure \ref{fig:A_hole_Peierls_distortion} shows the spectral function for the phonon distortion model with $N_e=17$ and $N=11$. In this case, the polariton gap opens up in the lower band (hole states), with the corresponding polariton edge modes, and closes at large values of $\hbar\omega_c$ before reaching the bottom of the lower band. 

The single particle spectral density, or more generally the single particle Green function, describes the excitations of the system upon adding or removing a fermion. It therefore naturally appears when describing linear (charge) transport properties. Because this involves low energy excitations, that is near the Fermi energy, the (resonant) polariton edge modes cannot be observed in this type of experiment. To detect them, high energy (non-linear) transport or spectroscopic methods, such as ARPES, are required. 
\subsection{Cavity boson spectral function}
Alternatively, one could search for probes able to detect excited states of the system with a fixed number of fermions. One possibility is to access the  retarded bosonic Green function associated to the coordinate $X_b=b+b^\dagger$, 
\begin{equation}
D_b^{R}(t)=-i\theta(t)\langle GS|\left[X_b(t),X_b(0)\right]|GS\rangle\,,
\end{equation}
from which the corresponding spectral function, defined as $B(\ve)=-\frac{1}{\pi}\mathrm{Im}D_b^R(\ve)$, can be obtained, with
\begin{eqnarray}
D_b^R(\ve)&=&\langle GS|X_b\frac{1}{\ve+\ci\eta-(H-E_{GS})}X_b|GS\rangle
\nonumber\\
&&-\langle GS|X_b\frac{1}{\ve+\ci\eta+(H-E_{GS})}X_b|GS\rangle\,.
\label{eq:DR_general}
\end{eqnarray}
Note that since in our case $X_a=a+a^\dagger=e^r(b+b^\dagger)+2\alpha$, the spectral functions of $X_a$ and $X_b$ only differ by a multiplicative factor $e^{2r}$, namely $D_a^R(\ve)=e^{2r}D_b^R(\ve)$. 

\begin{figure}[t]
    \centering
    \includegraphics[width=0.99\columnwidth]{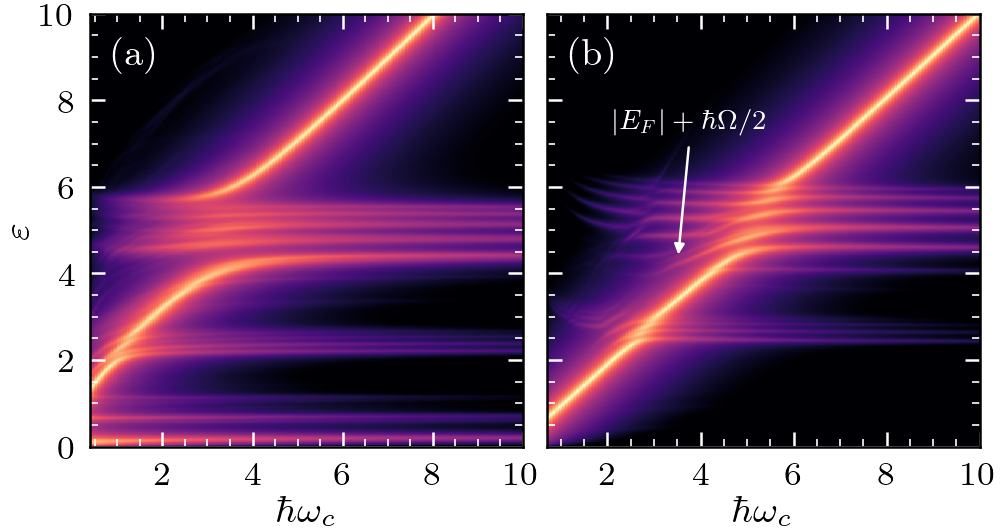}
    \caption{Boson spectral density $B(\varepsilon)$ as a function of the bare cavity energy $\hbar\omega_c$, obtained by exact diagonalization in the transformed basis with a two-boson cutoff (hence below $\hbar\omega_c\sim 2$ the results are qualitative): (a) Peierls phase model; (b) phonon distortion model. The rest of the parameters are as in Fig.~\ref{fig:A_bulk_gap+effect_transf}(a) and (b), respectively. The arrow in (b) indicates the peak at $\varepsilon \simeq |E_\mathrm{F}| + \hbar\Omega/2$, associated with transitions from the Fermi level into the polariton edge mode; this feature is absent in (a).} 
    \label{fig:D_boson_Peierls_distortion}
\end{figure}

\begin{figure}[t]      
    \centering
    \includegraphics[width=0.99\columnwidth]{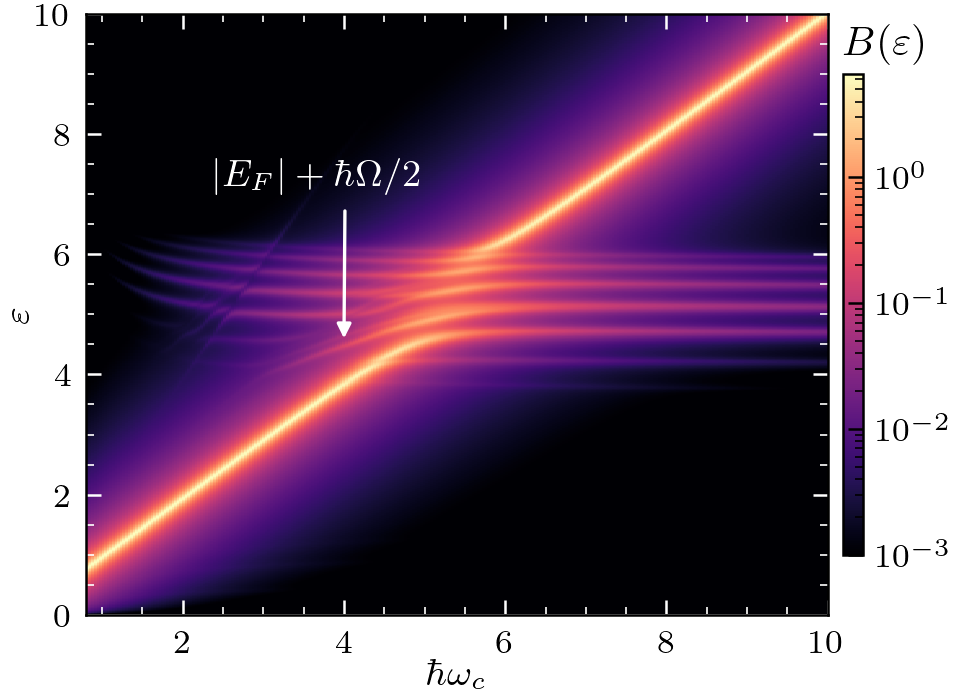}
    \caption{Boson spectral density $B(\varepsilon)$ as a function of the bare cavity energy $\hbar\omega_c$ for the phonon distortion model in the trivial phase ($t_1 > t_2$), obtained by exact diagonalization in the transformed basis with a two-boson cutoff. The parameters are as in Fig.~\ref{fig:D_boson_Peierls_distortion}(b) but with $t_1=2.0$ and $t_2=1.0$. In contrast to Fig.~\ref{fig:D_boson_Peierls_distortion}(b), the features associated with transitions between occupied bulk states and the zero-energy edge modes are absent, whereas the peak at $\ve\simeq|E_\mathrm{F}|+\hbar\Omega/2$ (arrow), associated with the polariton edge mode, is still present.}
    \label{fig:B_trivial}     
\end{figure}

Color maps of $B(\ve)$ as a function of the bare cavity energy for the PPM and the PDM are shown in Figs. \ref{fig:D_boson_Peierls_distortion}(a) and \ref{fig:D_boson_Peierls_distortion}(b), respectively. Clear lower and upper polariton branches (anti-crossings) emerge due to the (resonant) coherent coupling of the cavity boson and  particle-hole excitations. Because the system is finite, the spectrum of particle-hole excitations is discrete, so individual crossings are visible. For larger systems they evolve into a broad continuum and only the first and last crossings remain (collective damping of the cavity mode) in the PPM. Since this is mainly a bulk effect, the energy range where this occurs is essentially determined by the first and the last resonant vertical particle-hole excitations, namely when $\hbar\Omega\sim|\tilde{\ve}_{k_F-}-\tilde{\ve}_{k_F+}|=2|E_\mathrm{F}|$ and $\hbar\Omega\sim W=|\tilde{\ve}_{0-}-\tilde{\ve}_{0+}|$ where $W$ is the total single particle bandwidth of $H_{00}$ and $\tilde{\ve}_{k\sigma}$ the corresponding fermion single particle bulk dispersion. 
A  similar effect occurs in the topological phase, $|t_1|<|t_2|$, when the SSH edge modes appear. There, a new damping region appears determined by the transitions between the occupied bulk states and the empty edge modes, namely $|\tilde{\ve}_{k_F-}|\lesssim\hbar\Omega\lesssim W/2$, being a finite size effect since it relies on the overlap between edge and bulk states. This contribution is absent for $|t_1|>|t_2|$, see Fig.~\ref{fig:B_trivial}. All these results can be obtained from the equation of motion (EOM) using the random phase approximation  (RPA) of the boson spectral function $D_a^{R}(\omega)\sim 2\omega_c/(\omega^2-\omega_c^2-2\omega_c\,\Sigma_{\mathrm{RPA}}(\omega))$ with $\Sigma_{\mathrm{RPA}}(\omega)=\avg K_0+\gf JJ^0_\omega$ (see Appendix \ref{Sec:D_RPA}), which becomes exact for a single collectively coupled mode in the thermodynamic limit \cite{Vlasiuk_CavityinducedChargeTransfer_2023,Roman-Roche_LinearResponseTheory_2025}.

The most interesting effect from the edge, however, is the appearance of a peak at $\ve\sim |E_\mathrm{F}|+\hbar\Omega/2$. As for the bulk-edge transitions discussed above, this is also a finite size effect but it involves a transition from an occupied bulk state ($E_\mathrm{F}$) to the polariton edge mode ($\hbar\Omega/2$). This peak can be easily identified in the plot by its slope, close to $1/2$, which measures the boson content of the edge state, as a function of $\omega_c$ and its independence of the relation between $t_1$ and $t_2$. This feature cannot appear in the RPA calculation, which only accounts for the undressed fermions: it uses the zeroth-order correlator $\gf JJ^0_\omega$, and  neglects the (entangled) polariton states in the decoupling procedure. Including higher order correlators in the EOM leads to a similar scheme as the one we discuss in the next section---other alternatives include adding GW corrections to $\gf JJ^0_\omega$.    

\subsection{Green functions in a truncated natural frame\label{Sec:Green_natural}}
The transformed boson vacuum provides an efficient starting point for the many-body problem. It is then a good approximation, as shown by the ED results, to truncate the boson Hilbert space and retain only a few excitations. In what follows we use the natural frame, obtained
self-consistently as the fixed point of $\langle b\rangle=\langle bb\rangle=0$ evaluated in the (approximate) ground state described below, starting from the frozen frame. Since we are interested in the regime where $\hbar\omega_c$ is of the order of the bandwidth, and for the sake of simplicity, we restrict ourselves to the simplest non-trivial truncation possible and retain only the $n_b\leq n_\mathrm{max}=2$ sectors---the formalism can be generalized straightforwardly to a few more excitations, though it becomes numerically heavier. For the fermion spectral density retaining even one boson is enough as the main feature is the dressing due to polariton states. For the boson spectral function it is important to include the two boson states to balance processes adding and subtracting one boson---otherwise some peaks might appear shifted as compared with ED.

The truncated Hamiltonian can then be written as $H_T=\sum_{n,m=0}^{n_\mathrm{max}}H_{nm}\,|n\rangle\langle m|$
where $H_{nm}=\xi_{nm}+\sum_{\mu,\nu} \gamma_{\mu\nu}^{nm}c_\mu^\dagger c_\nu$  and $|n\rangle$ denotes the Fock states of the transformed bosons $b$. 
It is convenient to introduce a block notation in the $\{\ket{0},\ket{1},\ket{2}\}$ boson basis,
\begin{equation}
H_T=
\begin{pmatrix}
H_{00} & H_{01} &H_{02}
\\
H_{10} & H_{11} &H_{12}\\
H_{20} & H_{21} &H_{22}
\end{pmatrix}.
\end{equation}
The operators \(H_{nn}\) preserve the boson number,
while the rest connect sectors differing by one or two  bosons. The fermion and boson Green functions, Eqs. \eqref{eq:G+general}, \eqref{eq:G-general} and \eqref{eq:DR_general}, are determined by the resolvent $\mathcal{G}(z)=(z-H_T)^{-1}$. Without any further simplification this involves the full fermionic Hilbert space.  

Taking into account that the formation of the polariton states mainly involves near resonant particle-hole excitations and that we are interested mainly in the range where the boson energy is of the order of the bandwidth, we restrict the fermion space so that only single particle-hole excitations are retained (SPHA). For that, we first diagonalize $H_{00}$, which is a quadratic Hamiltonian, to obtain the single particle orbitals $c^\dagger_\mu\ket{0}$ from where the reference Fermi sea ground state $|FS\rangle=\prod_ic_i^\dagger|0\rangle$ is built---from hereon $i,j,k,l$ label occupied orbitals  and  $p,q,p',q'$ label empty orbitals. In each particle-number sector we keep the Fermi sea and single particle--hole excitations of it
\begin{align}
\nonumber
\mathcal V_N&=\{|FS\rangle,\ |pi\rangle=c_p^\dagger c_i|FS\rangle\}\,,\\
\nonumber\mathcal V_{N+1}&=\{|p\rangle=c_p^\dagger |FS\rangle,\ |pq;i\rangle=c_p^\dagger c_q^\dagger c_i|FS\rangle\}\,,\\
\mathcal V_{N-1}&=\{|i\rangle=c_i|FS\rangle,\ |p;ij\rangle=c_p^\dagger c_jc_i|FS\rangle\}\,.
\end{align}
The ground state is the lowest eigenvector of $H_T$ with the fermionic states in $\mathcal V_N$
\begin{equation}
|GS\rangle=\sum_{n\le2}\Big(\phi_{FS,n}\,\ket{FS}\otimes\ket{n}+\sum_{pi}\phi_{pi,n}\,c_p^\dagger c_i|FS\rangle\otimes|n\rangle\Big)\,,
\label{eq:GS_projected}
\end{equation}
with its eigenvalue $E_{GS}$. Typically, for the cases analyzed here, more than $95\%$ of the weight is in $|FS,0\rangle$.
We refer to  the GS in Eq.~\eqref{eq:GS_projected} as the  \emph{projected} ground state. From this we calculate the probe vectors: (i)
$c_\alpha^\dagger|GS\rangle\in\mathcal V_{N+1}$, where $c^\dagger_\alpha=\sum_\mu U^*_{\alpha\mu}c_\mu^\dagger$ creates a fermion in a site of the chain or a given orbital, (ii) $c_\alpha^{}|GS\rangle\in\mathcal V_{N-1}$, and (iii) $X_b|GS\rangle=(b+b^\dagger)|GS\rangle$ that stays in $\mathcal V_N$ but changes the boson number by $\pm1$; the component pushed to $n=3$ by $b^\dagger$ acting on $n=2$ is dropped (the only truncation loss). To calculate the Green functions, we build $H_T$ in the $N\pm1$ sectors and compute the Lehmann sums  or the continued fractions from Lanczos started on the probe vectors, with energies measured from $E_{GS}$.
\begin{figure}[t]
    \centering    \includegraphics[width=\columnwidth]{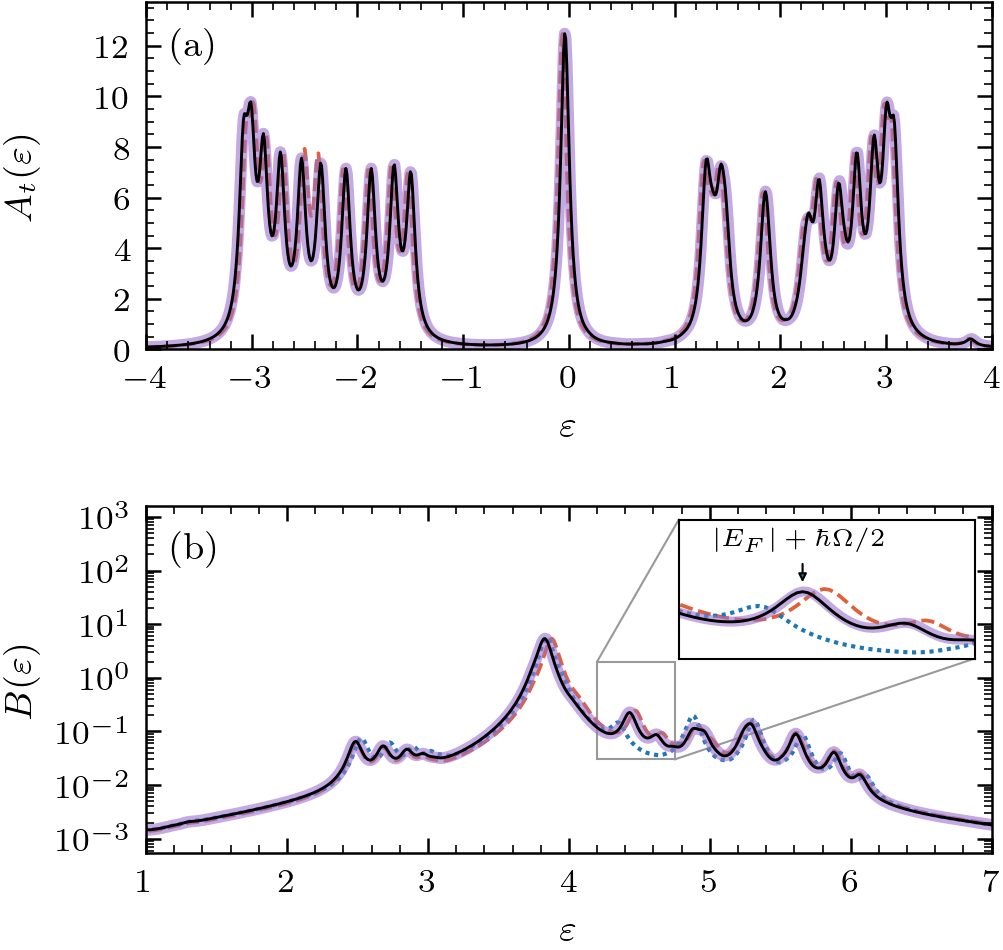}
    \caption{Comparison between exact diagonalization (ED, thin black line) and the  single particle-hole approximation (SPHA, thick light-purple line) for the phonon distortion model, both with a two-boson cutoff. (a) Total fermionic spectral density $A_t(\varepsilon)$; the orange dashed line is the SPHA with $|GS\rangle \simeq |FS\rangle \otimes |0\rangle$. (b) Boson spectral density $B(\varepsilon)$ on a logarithmic scale; the orange dashed line corresponds to $n_{\max}=1$ and the blue dotted line to the RPA. The inset magnifies the gray box: the peak at $\varepsilon \simeq |E_\mathrm{F}| + \hbar\Omega/2$, associated with the polariton edge mode, is captured by the SPHA but missed by the RPA. Parameters: $\hbar\omega_c \approx 4.0$, $g = 0.2$, $t_1 = 1.0$, $t_2 = 2.0$, $N = 11$, $N_e = 5$.}
   \label{fig:comparison_ED_CF}
\end{figure}

For the fermionic spectral function keeping the projected GS  always helps. If only $|FS\ra\otimes|0\rangle$ is kept, then the addition and removal states are dressed but the reference is not, which produces a rigid shift of all peaks; the projected ground state removes it, already with $n_{\max}=1$. For the bosonic spectral function it is important to use $n_{\max}=2$ to balance the correction to the excitation energy $E_{\rm exc}-E_{GS}$. Namely, to second order, and for the boson excitation that enters $B(\ve)$ (the matrix element of $\mathcal{G}$ in $\sim|FS\ra\otimes|1\rangle$) we have
\begin{eqnarray}
\nonumber
\delta E_{GS}&=&-\sum_{pi}\frac{|\gamma^{10}_{pi}|^2}{\Omega+\ve_p-\ve_i}\,, \\
\delta E_{\rm exc}&=&\sum_{pi}\frac{|\gamma^{10}_{pi}|^2}{\Omega-(\ve_p-\ve_i)}-\,2\sum_{pi}\frac{|\gamma^{10}_{pi}|^2}{\Omega+\ve_p-\ve_i}\,.
\end{eqnarray}
The correction to the GS energy corresponds to the $|FS\ra\otimes|0\rangle\to c_p^\dagger c_i|FS\rangle\otimes|1\rangle$ transition, while the two terms in the correction to the excited state correspond to the $|FS\ra\otimes|1\rangle\to c_p^\dagger c_i|FS\rangle\otimes|0\rangle$ and $|FS\ra\otimes|1\rangle\to c_p^\dagger c_i|FS\rangle\otimes|2\rangle$, respectively \footnote{At high filling, or strong collective coupling, $B$ additionally needs two-pair states in $\mathcal V_N$, namely $\mathcal V_N^{(2)}=\big\{|FS\rangle,\ |pi\rangle,\ |pq;ij\rangle=c_p^\dagger c_q^\dagger c_jc_i|FS\rangle\ (p<q,\ i<j)\big\}$, since the GS contains $|pi,1\rangle$; the one-pair states reached when the boson is absorbed, $|pi,0\rangle$, must be able to make the analogous excursion $|pi,0\rangle\to|pq;ij,1\rangle$, which requires a second pair. The number of such channels grows like $N_{\rm occ}N_{\rm emp}$ times the collective coupling, so two-pair states become necessary at high filling. }. The factor $2$ in the second term ($|\langle2|b^\dagger|1\rangle|^2=2$) exceeds the one in $\delta E_{GS}$---in fact $\Sigma_{\mathrm{RPA}}(\Omega)\sim \delta E_{\rm exc}-\delta E_{GS}$ (see appendix \ref{Sec:D_RPA}).

\begin{figure}[t]
    \centering
    \includegraphics[width=0.99\columnwidth]{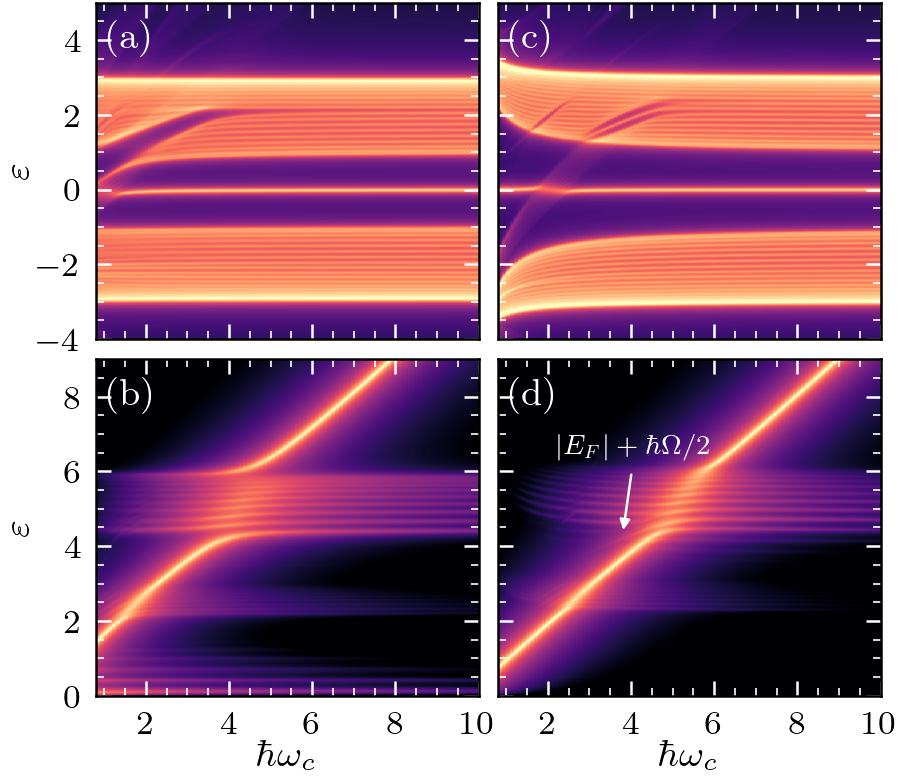}
    \caption{Total fermionic spectral density $A_t(\varepsilon)$ [(a), (c)] and boson spectral density $B(\varepsilon)$  [(b), (d)] as a function of the bare cavity energy $\hbar\omega_c$, obtained within the single particle-hole approximation in the truncated boson sector for $t_1=1.0$, $t_2=2.0$, $N=20$ and $N_e=10$. (a), (b) Peierls phase model with $g_j = 0.2$. (c), (d) Phonon distortion model with $g = 0.12$. The arrow in (d) indicates the peak at $\varepsilon \simeq |E_\mathrm{F}| + \hbar\Omega/2$, associated with the polariton edge mode, which is absent in (b). Power-law [(a), (c)] and logarithmic [(b), (d)] color scales.}
    \label{fig:CF_spectral}
\end{figure}

\begin{figure}[t]
    \centering
    \includegraphics[width=0.99\columnwidth]{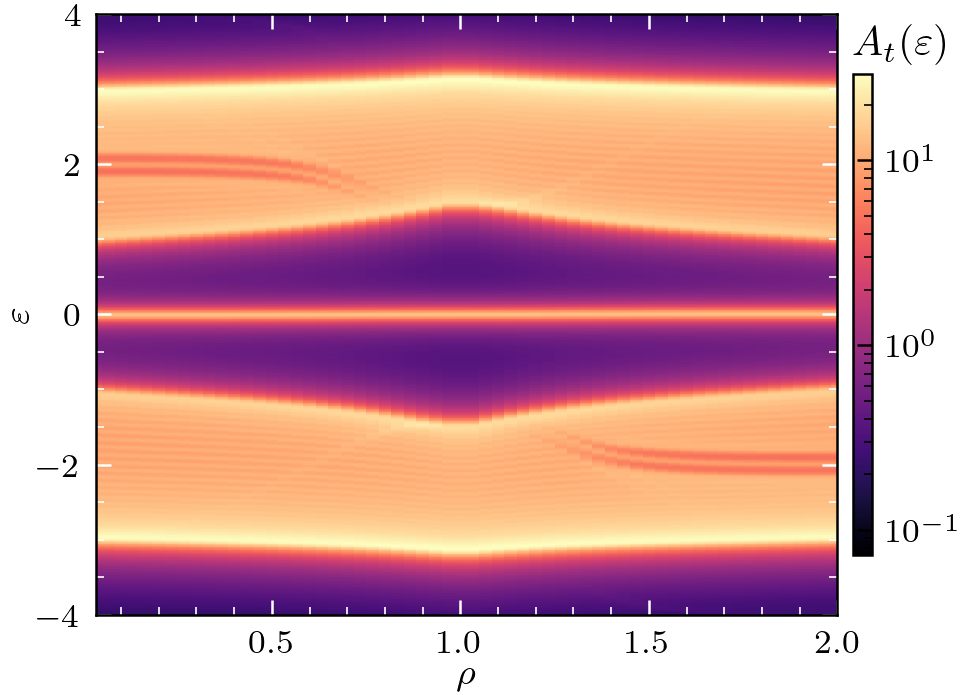}
    \caption{Total spectral density $A_t(\varepsilon)$ as a function of the filling $\rho$ for the phonon distortion model, obtained within the single particle-hole approximation, for $N=30$, $\hbar\omega_c=4.0$ and $g=0.08$. For $\rho<1$ the polariton gap and its edge mode appear in the upper band, whereas for $\rho>1$ they appear in the lower band (hole states). In a window around half filling, $0.7\lesssim\rho\lesssim1.3$, where $|E_\mathrm{F}|<\hbar\Omega/2$, the resonant states lie inside the Fermi sea and the gap is closed by Pauli blocking.}
    \label{fig:filling}
\end{figure}

Figure \ref{fig:comparison_ED_CF} shows a comparison of both spectral functions obtained using ED and the single particle-hole approximation (SPHA) in the truncated boson sector $n_\mathrm{max}=2$ for the PDM. The agreement is very good. In the case of $A_t(\ve)$ we also include the SPHA results using $\ket{GS}\simeq\ket{FS}$ while for $B(\ve)$ we show the corresponding results for $n_\mathrm{max}=1$. In the latter case we also show the RPA result, which does not capture the edge polariton feature.
The spectral functions as functions of $\hbar\omega_c$ for larger systems are shown in Fig. \ref{fig:CF_spectral} for both models---notice again that only the PDM presents a polariton edge mode in the fermion spectral function and the associated $1/2$-feature in the bosonic one. Figure \ref{fig:filling} shows the filling dependence of $A_t(\ve)$ for an even larger system where the gap closes in a window around half-filling where $\hbar\Omega>|\tilde{\ve}_{k_F-}-\tilde{\ve}_{k_F+}|$ and Pauli blocking is effective.  

\begin{figure}[t]
    \centering
    \includegraphics[width=0.9\columnwidth]{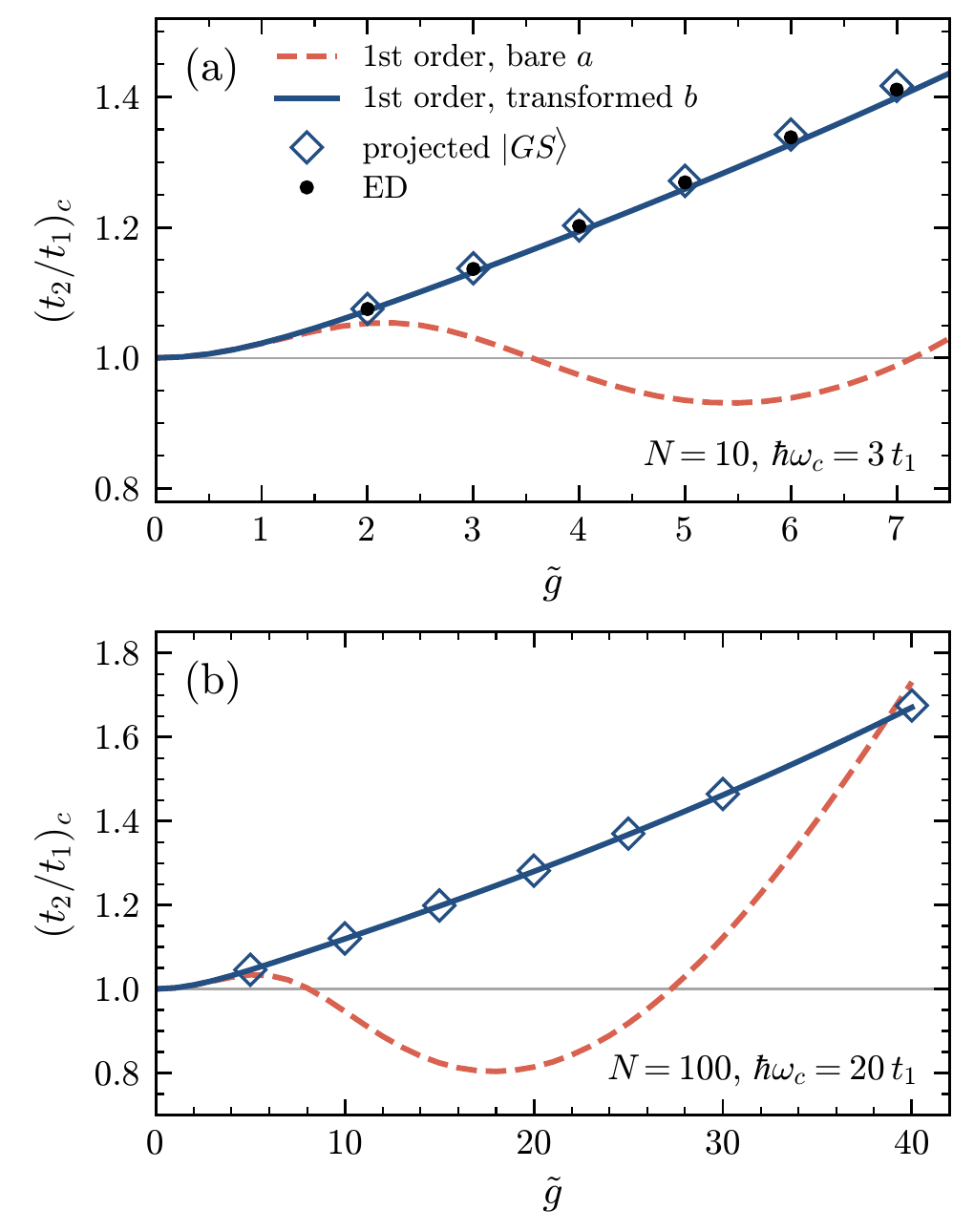}
    \caption{Critical ratio $(t_2/t_1)_c$ of the topological transition as a
function of the coupling $\tilde{g}$ for the PPM on a ring at half filling with: $g_1=\tilde{g}\,b_0/\sqrt{N}$ and $g_2=\tilde{g}\,(1-b_0)/\sqrt{N}$, with $b_0=0.25$. (a) $N=10$, $\hbar\omega_c=3\,t_1$; (b) $N=100$, $\hbar\omega_c=20\,t_1$. Lines:
high-frequency expansion to first order plus Hartree--Fock, performed in the
basis of the bare boson $a$ (dashed) and of the transformed boson $b$
(solid). Diamonds: projected $|GS\rangle$, Eq.~\eqref{eq:GS_projected}, in the frozen frame, with $|FS\rangle$ chosen to minimize the energy. Dots in (a): exact diagonalization. The transition corresponds to the kink of the ground-state energy (a level crossing between states of opposite inversion parity); for ED it is located from the simultaneous jump of the many-body polarization. The reentrance appears only in the bare basis. The dashed line in (b) reproduces the result of Ref.~\cite{Sueiro_FloquetTheoryLattice_2025} in the range of $\tilde g$ shown there.}
\label{fig:reentrance}
\end{figure}

It is worth noticing that both the hopping and the boson-energy renormalizations are important and must be determined self-consistently, as the Gaussian transformation does. This is particularly relevant for the shift of the topological transition induced by the cavity dressing in the PPM \cite{Dmytruk_ControllingTopologicalPhases_2022}---here we refer to the edge states at $\ve=0$ inside the SSH gap. Recently \cite{Sueiro_FloquetTheoryLattice_2025}, this transition was analyzed using a high-frequency expansion to first order in $1/\omega_c$, combined with a Hartree--Fock treatment of the cavity-mediated interactions. A non-monotonic (reentrant) phase boundary was found at strong coupling, in contrast with the mean-field result, and the difference was attributed to light--matter entanglement. The expansion was, however, performed around the bare boson vacuum. To first order in $1/\omega_c$ it effectively linearizes the stiffening of the mode, $e^{2r}=\omega_c/\Omega\simeq 1-\langle\partial_X^2 H^{\mathrm{el}}\rangle/\hbar\omega_c$, which changes sign once the diamagnetic term becomes comparable to $\hbar\omega_c$, since $\langle\partial_X^2 H^{\mathrm{el}}\rangle$ is a collective, size-independent quantity. In the transformed frame this ratio is resummed self-consistently, Eq.~\eqref{eq:FinalCaseA}. To test this (see Fig.~\ref{fig:reentrance}), we applied the same first-order expansion and Hartree--Fock treatment to the PPM Hamiltonian written in terms of the $b$ bosons. For the parameters of Ref.~\cite{Sueiro_FloquetTheoryLattice_2025} ($N=100$, $\hbar\omega_c=20\,t_1$) the reentrance disappears: the collective two-boson term that causes it vanishes in this frame, $\langle H_{20}\rangle=0$ [Eq.~\eqref{eq:Hnm_condition}], and the resulting boundary practically coincides with that of the self-consistent product state \cite{Dmytruk_ControllingTopologicalPhases_2022} and with our method. Since a unitary transformation cannot change the topology of the exact ground state, the disagreement between the two expansions reflects the truncation. To decide between them we solved exactly (ED) a ring with $N=10$ and $\hbar\omega_c=3\,t_1$, where the expansion in the bare basis also displays a reentrance. The exact boundary, i.e.\ the critical ratio $t_2/t_1$ as a function of the coupling, is monotonic. It is well reproduced by the expansion in the transformed basis and by our method (using either the projected $|GS\rangle$ or the frozen $|FS\rangle$), while the expansion in the bare basis deviates significantly. We conclude that the reentrance is an artifact of expanding in the bare boson basis rather than a signature of light--matter entanglement, which, although present, has a small effect on the phase boundary.
In fact, if we define $\rho_B=\mathrm{Tr}_F \ket{GS}\bra{GS}$, where the trace is taken on the fermionic variables, then $S=-\mathrm{Tr}_B \rho_B \ln\rho_B$ is the fermion-boson entanglement entropy. Since the Gaussian transformation cannot change the eigenvalues of $\rho_B$, $S$ remains invariant under such transformation. In the natural frame, if we define a Gaussian state $\rho_G$ with the same  quadratic moments as our system, it turns out it corresponds to a thermal state \cite{Weedbrook2012} with entropy $S_G=(\langle b^\dagger b\rangle_\mathrm{min}+1)\ln(\langle b^\dagger b\rangle_\mathrm{min}+1)-\langle b^\dagger b\rangle_\mathrm{min}\ln(\langle b^\dagger b\rangle_\mathrm{min})$. Therefore, because Gaussian states maximize the entropy at fixed moments \cite{Wolf2006}, we have 
\begin{equation}
    S\leq S_G\,.
\end{equation}
Hence, any fermion-boson entanglement forces $\langle b^\dagger b\rangle_\mathrm{min}>0$. On the other hand, $\langle b^\dagger b\rangle_\mathrm{min}=0\Leftrightarrow \ket{GS}=\ket{\text{fermions}}\otimes\ket{\text{Gaussian boson}}$. In our simulations, $\langle b^\dagger b\rangle_\mathrm{min}$ is typically smaller than $\sim10^{-2}$ so that the natural frame is almost optimal and the entanglement entropy small. In the perturbative regime, $\rho_B$ can be obtained from Eq.~\eqref{eq:GS_projected}, and takes the approximate form $\rho_B\simeq(1-w_1)\ket{0}\bra{0}+w_1\ket{1}\bra{1}$ with $w_1=\sum_{pi} |\phi_{pi,1}|^2\simeq\langle b^\dagger b\rangle_\mathrm{min}$. Clearly $\langle b^\dagger b\rangle_\mathrm{min}$ is of the order of $N_\mathrm{occ}g^2$, assuming less than half filling and mostly vertical transitions. Thus $\langle b^\dagger b\rangle_\mathrm{min}$ remains finite in the thermodynamic limit. Note that, according to Eq. \eqref{eq:N_min_spectrum}, $\langle b^\dagger b\rangle_\mathrm{min}$ can be directly obtained from the spectrum of the original $a$ boson---in the Coulomb gauge (PPM), the $a$ boson is associated to the transverse electric field and so its spectrum can be directly accessed from the leakage radiation of the cavity (cavity transmission/reflection spectroscopy  was suggested as a tool in Ref. \cite{Perez-Gonzalez_TopologyDetectionCavity_2022} to detect SSH edge states)---we note that $S$ is a gauge dependent quantity so this correspondence is only valid for the Coulomb gauge.

\section{2D systems \label{2Dsys}}
The physical processes that lead to the closing of the polariton gap rely only on the occupation of the resonant states, hence the argument equally applies to fermionic systems in any dimension. In $2$D systems the gap survives only on the part of the resonance contour outside the Fermi sea. 

In graphene, for instance, the anomalous gap (of order $g$) that appears under circularly polarized light \cite{Usaj2014a}, exists only for $|E_\mathrm{F}|>\hbar\Omega/2$ (with the Dirac point at zero energy), and it is absent in the neutral system.
To explicitly show this it is enough to make a perturbative calculation (lowest order in $g$) of the fermionic spectral function. The Hamiltonian describing the coupling between the circularly polarized cavity mode and the graphene sheet is given by a generalization of Eq. \eqref{eq:Hgeneral_append} with 
\begin{equation}
H^{\mathrm{el}}_\mathrm{graph}=-\sum_{\la i,j\ra}t_{ij}e^{i g (\bm{\epsilon}\cdot\bm{d}_{ij} a+\bm{\epsilon}^*\cdot\bm{d}_{ij} a^\dagger)}c_i^\dagger c_j+\hc\,.
\label{eq:graphene}
\end{equation}
Here, $\bm{\epsilon}=(\xv+\ci\yv)/\sqrt{2}$ is the polarization vector, $\bm{d}_{ij}=\bm{r}_i-\bm{r}_j$ is the bond vector between the sites at position $\bm{r}_i$ and $\bm{r}_j$ (in units of the bond length) and the sum runs over all nearest-neighbors sites of the hexagonal lattice (each bond counted once). For bulk graphene, the natural frame transformation is not required since in bulk $C_3$ symmetry guarantees, for circularly polarized light, that $\avg{a}=0$ and $\avg{\delta a \delta a}=0$. Only small corrections coming from breaking of the $C_3$ symmetry at the edge of the sample remain, which can be handled without the need of the transformation. We notice, however, that despite the absence of squeezing, the frequency of the cavity photon is, in general, renormalized.  

We can then write the Hamiltonian in normal-ordered form as before, $\tilde{H}_\mathrm{graph} = \sum_{m,n}\mathcal{H}_{mn}\,a^{\dagger m}a^n$ but in terms of the $a$ photons and define the corresponding matrix elements $H_{mn}^\mathrm{graph}=\langle m|\tilde{H}_\mathrm{graph}|n\rangle$. This allows to write 
\begin{equation}
    H_\mathrm{graph}\simeq H_{00}^\mathrm{graph}+H_{10}^\mathrm{graph} a^\dagger+H_{01}^\mathrm{graph} a+\hbar\omega_c\, a^\dagger a\,.
\end{equation}
To obtain the fermionic spectral function from here, we use the perturbative Fan-Migdal approximation \cite{Giustino2017,Mahan2000} described in Appendix~\ref{Sec:Fan-Migdal_EOM} with $M=H_{01}^\mathrm{graph}$. To show the emergence of polariton edge states, we consider a ribbon geometry of width $W$. Since the quasi-momentum $k$ along the edge of the ribbons is well defined, we can Fourier transform the Hamiltonian, $H_\mathrm{graph}=\sum_k H_\mathrm{graph}(k)+\hbar\omega_c\, a^\dagger a$, with the corresponding terms $H_{mn}^\mathrm{graph}(k)$. Here, $k$ is taken as a quasicontinuum variable, yet the effect of the cavity mode on the fermions is a mesoscopic effect, as discussed before, and only observable in finite size samples. Because the cavity mode is homogeneous, only vertical transitions in $k$ are allowed. Therefore, the spectral function at the edge is given by 
\begin{equation}
  A_\mathrm{edge}(k,\omega)=-\frac{1}{\pi}\mathrm{Im}\mathrm{Tr}_\mathrm{cell}\left(\big[\omega+\ci\eta-\bm{H}_{00}^\mathrm{graph}(k)-\bm{\Sigma}(k,\omega)\big]^{-1}\right)\,,
  \label{eq:A_graphene}
\end{equation}
with
\begin{eqnarray}
\nonumber
\Sigma_{nq}(k,\omega)&=&\sum_l\left[\frac{M_{nl}(k)\,(n_B+1-f_l(k))\,M^*_{ql}(k)}{\omega+\ci\eta-\ve_l(k)-\hbar\Omega}\right.\\
    &&+\left.\frac{M^*_{ln}(k)\,(n_B+f_l(k))\,M_{lq}(k)}{\omega+\ci\eta-\ve_l(k)+\hbar\Omega}\right]
\label{eq:sigma_graphene}\,.
\end{eqnarray}
Here $M_{nl}(k)=(H_{01}^\mathrm{graph}(k))_{nl}$ in the basis that diagonalizes $H_{00}^\mathrm{graph}$, $\ve_l(k)$ are the eigenvalues of the latter, $\mathrm{Tr}_\mathrm{cell}(\cdot)$ takes the trace over the unit cell at the edge of the ribbons and $\Omega$ is the boson renormalized frequency (see below). Equation \eqref{eq:A_graphene} then involves a matrix inversion in the single particle Hilbert space.  Note that: (i) when $n_B=0$ (the case of interest here, vacuum reference state), the weights $1-f_l(k)$ and $f_l(k)$ are relevant so a complete Pauli blocking of a channel is possible;  (ii) for  $n_B\gg1$ the weight in both terms is roughly $n_B$, the $f_l(k)$ drops out at relative order $1/n_B$, and \eqref{eq:sigma_graphene} becomes the second-order (time-averaged) Floquet self-energy corresponding to a squared driving amplitude proportional to $g^2n_B$; (iii) Eq. \eqref{eq:sigma_graphene} reproduces the results in Ref.~\cite{Wang2019} for the continuum Dirac model at $E_\mathrm{F}=0$.

Equation \eqref{eq:sigma_graphene} is exact to order $g^2$ if we count per electron. However, collective quantities scale with the number of electrons coupled to the single mode, $N_e$: the photon self-energy $\Pi\sim g^2N_e$, $\langle b^\dagger b\rangle_\mathrm{min}\sim g^2N_{\rm occ}$. Then, terms of order $g^4N_e$ in $\Sigma$ are not small compared with $g^2$. Nevertheless, their leading part is the renormalization of the boson frequency and is resummed by using the renormalized $\hbar\Omega$ as an input. The Peierls expansion also contains $a^2$, $a^{\dagger2}$ and $a^\dagger a$ terms of order $g^2$. To order $g^2$ in $\Sigma$ they enter only through their first-order, static average in the frozen $GS$, $\ev{aa^\dagger+a^\dagger a}_0=2n_B+1$. This is the Debye--Waller factor already included in $H_{00}^\mathrm{graph}$ and in $H_{01}^\mathrm{graph}$. Finally, $n_B$ is the population of real, uncorrelated photons in the frozen GS ($\rho_0$ in Appendix~\ref{Sec:Fan-Migdal_EOM}). The virtual photons of the ground state ($\langle b^\dagger b\rangle_\mathrm{min}$) are correlated with particle--hole pairs; they are accounted for in the neglected $\ev{a\,c^\dagger c}_{\rm GS}$ and must not be considered as part of $n_B$---in particular they do not lift the Pauli blocking.
\begin{figure}[t]
  \includegraphics[width=0.99\columnwidth]{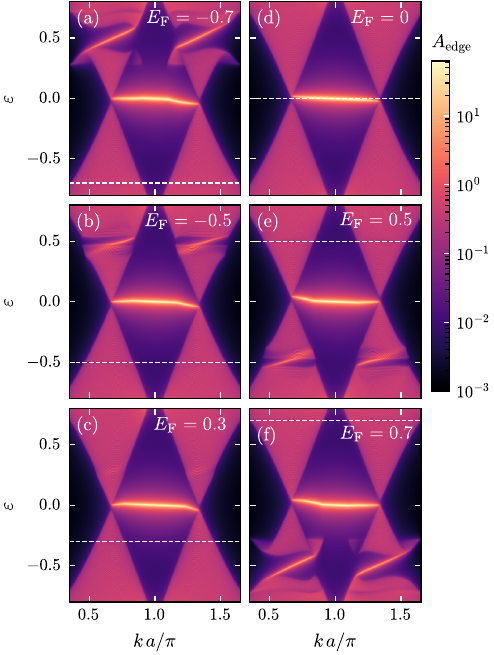}
  \caption{Edge spectral function $A_{\rm edge}(k,\varepsilon)$ of a zigzag graphene ribbon ($W=320$) coupled to a circularly polarized cavity mode, obtained with the Fan--Migdal self-energy Eq. \eqref{eq:sigma_graphene}, for (a) $E_\mathrm{F}=-0.7$, (b) $-0.5$, (c) $-0.3$, (d) $0$, (e) $0.5$ and (f) $0.7$ (dashed lines). The two Dirac cones at $K$ and $K'$ are clearly visible, together with the polaritonic edge modes at either $\hbar\Omega/2$ or $-\hbar\Omega/2$ and the Haldane-type mode near the Dirac point. Panels (b) and (e) are at the threshold, where the anomalous gap is only partly open.
  The following parameters were used: $g=0.1$, $\hbar\Omega=1$, $k_BT=0.01$, $\eta=0.005$ (units of $t$)  and $a=\sqrt{3}a_0$ with $a_0$ the C-C bond length.}
  \label{fig:graphene_edge_mu}
\end{figure}

Figure \ref{fig:graphene_edge_mu} shows the edge spectral function $ A_\mathrm{edge}(k,\omega)$ for a zigzag ribbon of $W=320$ sites and different doping: hole doped (a-c), neutral (d) and electron doped (e-f). While the edge states near the Dirac point (Haldane type) are always present, the resonant polariton edge states (anomalous edge mode) only  appear for  large doping:  $E_\mathrm{F}<-\hbar\Omega/2$ for holes, gap at $\ve\sim\hbar\Omega/2$, and $E_\mathrm{F}>\hbar\Omega/2$ for electrons, gap at $\ve\sim-\hbar\Omega/2$. At small doping the polaritonic gap closes (as in the 1D case) and the edge mode disappears. Note also that the Fermi surface at finite doping introduces  two kinks in the central edge mode: they occur at $k=K+k_F$ and $K'-k_F$ because the transitions are vertical and the Pauli factors $f_l(k)$ change there (only one of the two kinks is clearly visible in the figure due to the scale). A similar bulk effect is apparent in panel (c).

It is worth noticing that the doping effect described here is not the same as the one mentioned in Ref. \cite{Liu2025}. There the authors worked in the Floquet regime where the gaps and edge modes are always present and the Pauli blocking in their case was related to how such Floquet states are filled (their conditions for observing non-trivial effects are, in fact, opposite to ours).  A recent work \cite{Karle_HybridLightmatterBoundaries_2025} studied a graphene ribbon coupled to a circularly polarized cavity mode, identifying single particle chiral edge modes inside the (polariton) gaps. As  expected, the energy dispersion of these polariton modes is fully consistent with  Floquet calculations \cite{Usaj2014a,Perez-Piskunow2015}. To address finite electron densities, the authors in Ref.~\cite{Karle_HybridLightmatterBoundaries_2025}  computed the many-body charge gap using DMRG on finite periodic lattices and concluded that the single-electron picture of the edge modes can persist at finite density. Our results suggest a different reading: although their results are fully consistent with the Pauli-blocking mechanism discussed here (mentioned in their SM), they do not probe the anomalous (resonant) gap. In their finite density calculation the chemical potential is extremely close to the Dirac point and the charge gap calculated scales as $g^{2}$. Such scaling corresponds to virtual-photon
processes, whose second-order energies depend on which emission channels are Pauli allowed, i.e.\ by cavity-mediated self-energy and interaction terms, and its magnitude has the same form as the gap at the Dirac point found at half filling in the same work. Hence, the physics is that of the central gap generated by virtual photons (the cavity counterpart of the off-resonant Floquet Haldane mass), as the one shown in Fig.~\ref{fig:graphene_edge_mu}. On the other hand, a charge gap at the Fermi level is a ground-state property, whereas the anomalous edge modes live in a gap of the excitation spectrum at $\hbar\Omega/2$. A direct test separating the two mechanisms, as we did using the Fan-Migdal approximation, requires $\hbar\omega_c$ much larger than the level spacing near the Dirac point and sweeping the chemical potential through $\hbar\Omega/2$: the central (virtual) gap remains, whereas the resonant gap and its chiral edge modes disappear once $|E_\mathrm{F}|<\hbar\Omega/2$.

\section{Summary}
We have analyzed the anomalous (polaritonic) edge modes of cavity-coupled many-fermion lattice systems. For a single fermion the cavity system reproduces the phenomenology of anomalous Floquet phases, as anticipated in our introduction: resonant hybridization between the zero- and one-boson sectors opens a polariton gap near $\hbar\Omega/2$ in the upper band, which hosts polariton edge modes when the coupling has the appropriate symmetry (the PDM in the $1$D systems analyzed in detail or graphene in $2$D with circularly polarized light), while no such modes appear otherwise (the PPM discussed here). With many fermions this picture changes qualitatively. The resonant partner of an added particle at the resonant momentum is Pauli blocked whenever the corresponding lower-band state is occupied, so the polariton gap closes and the polariton edge mode merges into the continuum. A partially filled upper band gives the mirror effect in the hole spectrum. The anomalous edge modes are a property of the excitation spectrum, not of the many-body ground state, and they are invisible in low-energy (linear) transport. This is only valid for the anomalous (resonant) modes. The central-gap (Haldane-like) modes are not subject to this restriction: at
the Fermi level inelastic processes are suppressed by Pauli blocking and by the cavity vacuum,  so they are expected to behave as in a static Chern insulator.

For  $1$D systems, the cavity boson spectral function retains a signature of the polariton edge mode in finite samples: transitions from occupied bulk states at the Fermi level into the polariton edge modes give a peak at $\varepsilon\simeq|E_\mathrm{F}|+\hbar\Omega/2$, identified by its slope close to $1/2$ as a function of $\omega_c$ and its dependence on the filling. It is absent in the PPM, which has no polariton edge mode. This effect is not captured by a calculation in the RPA, since it neglects the dressing of the fermions. Like all edge-related features of a single extended mode, this signature scales as $1/N$. In $2$D systems this feature is expected to be washed out because, contrary to the $1$D case where the polariton edge mode is a single pole at fixed energy, in the $2$D case the polariton edge modes have a dispersion that crosses the bulk gap and therefore transitions with different energies are allowed, so an isolated feature in
$B(\ve)$ is not expected. Other ways to detect these anomalous edge modes, such as local tunneling or momentum-resolved spectroscopy, or cavity fields that vary on the scale of the sample, beyond the dipolar approximation used here, are promising and deserve further investigation.

\acknowledgements
We thank Nathan Goldman for his hospitality at ULB during early stages of this work and Lucila Peralta Gavensky for discussions. We acknowledge financial support from CONICET under grant PIP 11220250100515CO and by the Gordon and Betty Moore Foundation, Grant GBMF14019.

\textit{Use of AI statement:} Claude (Opus 5.5 and 5.6 models)  was used to check part of the analytical results, test and optimize our own numerical codes for 1D systems, and to develop new (optimized) codes that were the ones used to generate the plots. The Fan-Migdal code for graphene and the one used to check the absence of the topological reentrance in the PPM were fully developed using Claude. We use Claude to partially help us with parts of the manuscript draft, which the authors revised and corrected in detail. The authors take full responsibility for the content of the manuscript.  
\appendix
\section{Minimization of $\langle b^\dagger b\rangle$ by a Gaussian transformation\label{Sec:gaussian_transf}}
Let us define $\delta b=b-\langle b \rangle$, then $\la b^\dagger b\ra=\la \delta b^\dagger \delta b\ra+|\la b \ra|^2$. Since both terms are non-negative, minimizing $\la b^\dagger b\ra$ requires the minimization of each of them. We can always impose, with the adequate frame, that $\la b\ra=0$. The condition for this is that  $\alpha=\la a\ra$ (cf. Eq. \eqref{eq:a_transf}).  With that frame choice we have that $\delta b=b$. Using Eq. \eqref{eq:b_transf} we get
\begin{eqnarray}
\la b^\dagger b\ra&=&\cosh(2s) \left(\la \delta a^\dagger\delta a\ra+\frac12\right)-\frac12\\
\nonumber
&&-\sinh(2 s)|\la \delta a\delta a\ra|\cos(\vartheta-\arg\la \delta a\delta a\ra)\,,
\end{eqnarray}
 and so the condition $\vartheta=\arg\la \delta a\delta a\ra$ makes the last term to give its largest (negative) contribution. Under the last condition, the minimum of $\la b^\dagger b\ra$ can be found by requiring $\partial \la b^\dagger b \ra/\partial s=0$ that leads to a condition for $s$, namely $\tanh 2 s=2|\langle \delta a \delta a \rangle|/(2\langle \delta a^\dagger \delta a \rangle+1)$. With that, we recover Eq. \eqref{eq:N_min}, namely
\begin{equation}
\langle b^\dagger b\rangle_\mathrm{min}=\sqrt{\left(\langle \delta a^\dagger \delta a \rangle+\frac12\right)^2-|\langle \delta a \delta a \rangle|^2}-\frac12\,.    
\end{equation}
 
 It is straightforward to show that, when $\vartheta=\arg\la \delta a\delta a\ra$, we have $\la b b \ra= -\frac12 e^{i\arg\la \delta a \delta a \ra}\partial \la b^\dagger b \ra/\partial s$  and so the minimum condition also guarantees that $\la bb\ra=0$ in the natural frame.

In addition, since in any eigenstate and for any operator $A$, we have that $\la [A,H]\ra=0$, one can also write 
\begin{equation}
\la a\ra=-\frac{1}{\hbar\omega_c}\left\la\frac{\partial H^\mathrm{el}}{\partial a^\dagger}\right\ra\,,\qquad \la \delta a \delta a \ra=-\frac{1}{2\hbar\omega_c}\left\la \left\{\delta a,\frac{\partial H^\mathrm{el}}{\partial a^\dagger}\right\}\right\ra\,.
\end{equation}
For a Hamiltonian of the form shown in Eq. \eqref{eq:Hgeneral_append}, that reduces to  
\begin{equation}
\la a\ra=-\frac{1}{\hbar\omega_c}\left\la\frac{\partial H^\mathrm{el}}{\partial X}\right\ra\,,\qquad \la \delta a \delta a \ra=-\frac{1}{2\hbar\omega_c}\left\la \delta X\frac{\partial H^\mathrm{el}}{\partial X}\right\ra\,,
\end{equation}
the latter being a real number.
\section{Gaussian transformation for Peierls phase model\label{Sec:Gaussian_specific}}
As described in the main text, the Hamiltonian for this model reads 
\begin{equation}
H =H_{\mathrm{SSH}}(t_1[X],t_2[X])+\hbar\omega_c a^\dagger a\,,
\end{equation}
where $X=a+a^\dagger$. After performing the Gaussian transformation, the Peierls phase transforms into
\begin{eqnarray}
e^{ig_jX}
&=&
e^{2ig_j\operatorname{Re}\alpha}
e^{ig_je^r(b+b^\dagger)}\,,\\
\nonumber
&=&
e^{i2g_j\operatorname{Re}\alpha} e^{-g_j^2e^{2r}/2}
e^{ig_je^rb^\dagger}
e^{ig_je^rb}\,,
\end{eqnarray}
where in the last step we used the Baker--Campbell--Hausdorff identity. Expanding the exponential operators, we can write 
\begin{equation}
H_{\mathrm{SSH}}(t_1[X],t_2[X])=\sum_{m,n}\mathcal{H}_{mn}^{\mathrm{SSH}}b^{\dagger m}b^n\,,
\label{eq_app:HmnExpansion}
\end{equation}
with 
\begin{equation}
\Hcal_{mn}^{\mathrm{SSH}}=-\sum_jt_j e^{i2g_j\operatorname{Re}\alpha}e^{-\frac12 g_j^2e^{2r}}\frac{(ig_je^r)^{m+n}}{m!n!}c_{j+1}^\dagger c_j+\hc.
\label{eq_app:Hmn_SSH_phase}
\end{equation}
Following the prescription  given by Eq.~\eqref{eq:Hnm_condition2}, where
$\Hcal_{10}^\mathrm{el}=\Hcal_{10}^\mathrm{SSH}$, 
\begin{equation}
\Hcal_{00}^{\mathrm{SSH}}=-\sum_jt_j e^{i2g_j\operatorname{Re}\alpha}e^{-\frac12 g_j^2e^{2r}}c_{j+1}^\dagger c_j+\hc\,,
\label{eq:H00_SSH_phase}
\end{equation}
and taking into account that for time-reversal invariant equilibrium states,
$\langle \Phi|J_j|\Phi\rangle=0$ with $J_j=it_j\left(c_{j+1}^\dagger c_j-c_j^\dagger c_{j+1}\right)$ the bond-current operator, it is straightforward to show that $\alpha=0$. Consequently, the cavity does not induce a displacement of the photonic field. In this case $a^\dagger a$ simplifies to 
\begin{equation}
a^\dagger a=\cosh(2r)b^\dagger b+\frac{1}{2}\sinh(2r)\left(b^2+b^{\dagger2}\right)+\sinh^2r\,.
\end{equation}
The second condition in Eq.\eqref{eq:Hnm_condition2} reduces to
\begin{equation}
\frac{\hbar\omega_c}{2}
\sinh(2r)+\langle \Phi|\Hcal_{20}^\mathrm{SSH}|\Phi\rangle=0\,,
\label{eq:ExactSqueezing}
\end{equation}
where the operator $\Hcal_{20}^\mathrm{SSH}$ follows from  Eq.\eqref{eq_app:Hmn_SSH_phase}. Noticing that $\Hcal_{20}^\mathrm{SSH}=\Hcal_{11}^\mathrm{SSH}/2$, we can write the effective photon energy (defined in Eq.~\eqref{eq:SingleModeOmega}) as  
\begin{eqnarray}
\nonumber
\hbar\Omega&=& \hbar\omega_c \cosh(2r)+\langle \Phi|\Hcal_{11}^\mathrm{SSH}|\Phi\rangle\,,\\
\nonumber
&=&\hbar\omega_c \cosh(2r)+2\langle \Phi|\Hcal_{20}^\mathrm{SSH}|\Phi\rangle\,,\\
&=&\hbar\omega_c e^{-2r}\,.
\end{eqnarray} 
 Using this, we write Eq.~\eqref{eq:ExactSqueezing} as
\begin{eqnarray}
\nonumber
\Omega^2&=&\omega_c^2+\frac{4\Omega}{\hbar}\langle \Phi|\Hcal_{20}^\mathrm{SSH}|\Phi\rangle\,,\\
\nonumber
&=&\omega_c^2+\frac{2\,\omega_c}{\hbar}\sum_j g_j^2 t_j e^{-g_j^2\omega_c/2\Omega}\langle\Phi|c_{j+1}^\dagger c_j+\hc|\Phi\rangle\,,\\
\nonumber
&=&\omega_c^2+4\,\omega_c\Omega \langle\Phi|\frac{\partial \Hcal_{00}^\mathrm{SSH}}{\partial\hbar\omega_c}|\Phi\rangle\,,\\
&=&\omega_c^2+4\,\omega_c\Omega \frac{\partial E_{00}^\mathrm{SSH}}{\partial\hbar\omega_c}\,,
\label{eq:app_FinalCaseA}
\end{eqnarray}
which is the result presented in the main text. The last step is only valid if we take $\ket{\Phi}$ to satisfy $ \Hcal_{00}^\mathrm{SSH}\ket{\Phi}=E_{00}^\mathrm{SSH}\ket{\Phi}$. In the EOM approach of  Appendix~\ref{Sec:Green_append}, this approximation is equivalent to taking $\Sigma(\omega)=\avg K$ (the diamagnetic contribution). 

\section{ Exact expression for $D(\omega)$ and its connection with the natural frame\label{Sec:Green_append}}
We derive here some general expressions for the bosonic spectral density that are useful to understand the physical content of the natural frame.

Following Zubarev \cite{Zubarev1960} we introduce the following notation for the Fourier transform of a retarded Green function for bosonic operator $\gf AB_\omega=-\ci\int_0^\infty d t\,e^{\ci\omega t}\avg{[A(t),B]}$, which satisfies the equations of motion
\begin{eqnarray}
\nonumber
\omega\gf AB_\omega&=&\avg{[A,B]}+\gf{[A,H]}{B}_\omega\,,\\
&=&\avg{[A,B]}-\gf{A}{[B,H]}_\omega \,.
\end{eqnarray}
We are interested in $D(\omega)\equiv\gf{\delta X}{\delta X}_\omega=\gf XX_\omega$ with $X=a+a^\dagger$ and H of the form given in Eq. \eqref{eq:Hgeneral_append}. Introducing the notation $\pi=\ci (a^\dagger-a)$, $J=\partial_XH^\mathrm{el}$ and $K=\partial^2_{X} H^\mathrm{el}$ and using that (here we set $\hbar=1$) $[X,H]=\ci\omega_c\pi$, $[\pi,H]=-\ci\omega_cX-2\ci J$, $[J,X]=0$, $[J,\pi]=2\ci K$ one can show that: a) $\omega D(\omega)=\ci\omega_c\gf\pi X_\omega$ and $\omega\gf\pi X_\omega=-2\ci-\ci\omega_cD-2\ci\gf JX_\omega$, hence
\begin{equation}
(\omega^2-\omega_c^2)\,D(\omega)=2\omega_c\big[1+\gf JX_\omega\big]\,.
\end{equation}
Similarly,  $\omega\gf JX_\omega=-\ci\omega_c\gf J\pi_\omega$ and $\omega\gf J\pi_\omega=2\ci\avg K+\ci\omega_c\gf JX_\omega+2\ci\gf JJ_\omega$, so that
\begin{equation}
(\omega^2-\omega_c^2)\,\gf JX_\omega=2\omega_c\big[\avg K+\gf JJ_\omega\big]\,.
\end{equation}
By combining these equations, $D(\omega)$ can be cast in a Dyson form, $D(\omega)=D_0(\omega)+D_0(\omega)\Sigma(\omega) D(\omega)$,
\begin{equation}
D(\omega)=\frac{2\omega_c}{\omega^2-\omega_c^2-2\omega_c\,\Sigma(\omega)}
\end{equation}
where $D_0(\omega)=2\omega_c/(\omega^2-\omega_c^2)$ and 
\begin{equation}
 \Sigma(\omega)=\frac{\avg K+\gf JJ_\omega}{1+D_0(\omega)(\avg K+\gf JJ_\omega)}\,
\label{eq:dysonexact}
\end{equation}
Here $\avg K$ is the exact ground-state average (including boson fluctuations) and $\gf JJ_\omega$ contains all vertex corrections and multi-boson processes.

It is interesting to connect these results with the natural frame transformation. Introducing the spectral density $B(\omega)=-\frac1\pi\Im D(\omega+\ci\eta)$ one can show that: i)  $\int_0^\infty d\omega\,\omega\, B(\omega)=\omega_c$ (that derives from the fact that $[X,[H,X]]=2\omega_c$); ii)   at $T=0$ we have $\avg{\delta X^2}=\int_0^\infty d\omega\,B(\omega)$ and  $\avg{\delta\pi^2}=\int_0^\infty d\omega\,(\omega/\omega_c)^2B(\omega)$ so that
\begin{eqnarray}
\nonumber
\avg{ \delta a^\dagger \delta a }&=&\frac14 \int_0^\infty d\omega\, B(\omega) \left(1-\frac{\omega}{\omega_c}\right)^2\,,\\   
\avg{ \delta a \delta a }&=&\frac14 \int_0^\infty d\omega\, B(\omega) \left(1-\frac{\omega^2}{\omega_c^2}\right)\,.
\end{eqnarray}
From here, introducing the distribution $\mathcal{P}(\omega)=\frac{\omega}{\omega_c}B(\omega)$, we have that $\la b^\dagger b\ra_\mathrm{min}$ is entirely determined by the two moments of the boson spectral function
\begin{equation}
\la b^\dagger b\ra_\mathrm{min}=\frac12\sqrt{\avg{ \omega^{-1}}_\mathcal{P}\,\avg{\omega}_\mathcal{P}} -\frac12
\label{eq:N_min_spectrum}
\end{equation}
with $\avg\cdot_\mathcal{P}$ the average over the $\mathcal{P}$ distribution. Hence the boson spectrum has information about $\la b^\dagger b\ra_\mathrm{min}$.
\section{$D(\omega)$ in the RPA \label{Sec:D_RPA}}
In the RPA the exact self-energy Eq. \eqref{eq:dysonexact} is replaced by  its numerator evaluated in the uncorrelated (mean-field) reference state, i.e. the ground state of $H_{00}$,
\begin{equation}
\Sigma_{\rm RPA}(\omega)=\avg K_0+\gf JJ^0_\omega\,,
\end{equation}
with
\begin{equation}
\gf JJ^0_\omega=\sum_{i\,\rm occ}\sum_{p\,\rm empty}|J_{pi}|^2\,\frac{2(\tilde{\varepsilon}_p-\tilde{\varepsilon}_i)}{(\omega+\ci\eta)^2-(\tilde{\varepsilon}_p-\tilde{\varepsilon}_i)^2}\,.
\end{equation}
 This is valid for either an open or closed system. For a ring only vertical transitions contribute and $\tilde{\varepsilon}_p-\tilde{\varepsilon}_i=2 \tilde\varepsilon_k=2\sqrt{\tilde t_1^2+\tilde t_2^2+2\tilde t_1\tilde t_2\cos kd}$. Here $\hbar=1$. 

\section{Fan-Migdal approximation for the fermion self-energy\label{Sec:Fan-Migdal_EOM}}
The Fan-Migdal approximation for the electron self-energy is a standard perturbative treatment of the electron-phonon interaction in solids (see \cite{Giustino2017} and references therein, also \cite{Mahan2000}). Here we  briefly review its derivation for the sake of completeness.

Let us consider a Hamiltonian of the form $H=H_0+H_b+H_{\rm int}$, with $H_0=\sum_n \ve_n\,c_n^\dagger c_n$, $H_b=\Omega\,a^\dagger a$ and 
$H_{\rm int}=\sum_{pq}\big(M_{pq}\,a+M^\dagger_{pq}\,a^\dagger\big)c_p^\dagger c_q $ (in this section we take $\hbar=1$). Here $M^\dagger_{pq}=M^*_{qp}$, so that $H_{\rm int}$ is Hermitian, and of order $g$. For two fermionic operators $A$, $B$  the retarded Green function $\gf{A}{B}_t=-\ci\,\theta(t)\,\ev{\{A(t),B\}}$, with $\ev{\cdots}=\mathrm{Tr}(\rho\,\cdots)$, satisfy  
\begin{equation}
\omega\,\gf{A}{B}_\omega=\ev{\{A,B\}}+\gf{[A,H]}{B}_\omega .
\label{eq:eom_f}
\end{equation}
where $\gf{A}{B}_\omega=\int dt\,e^{\ci \omega t}\gf{A}{B}_t$ . The quantity we are interested in is $G_{nm}(\omega)=\gf{c_n}{c_m^\dagger}_\omega$.
From  Eq. \eqref{eq:eom_f} with $A=c_n$, $B=c_m^\dagger$ we get
\begin{equation}
(\omega-\ve_n)\,G_{nm}(\omega)=\delta_{nm}+\sum_l\Big[M_{nl}\,F^-_{lm}(\omega)+M^\dagger_{nl}\,F^+_{lm}(\omega)\Big]\,,
\label{eq:step1}
\end{equation}
with $F^-_{lm}(\omega)\equiv\gf{a\,c_l}{c_m^\dagger}_\omega$ and $F^+_{lm}(\omega)\equiv\gf{a^\dagger c_l}{c_m^\dagger}_\omega$. Using again Eq. \eqref{eq:eom_f} but with 
$A=a\,c_l$ one gets 
\begin{eqnarray}
\nonumber
(\omega-\ve_l-\Omega)\,F^-_{lm}(\omega)&=&\ev{a}\delta_{lm}
+\sum_q M_{lq}\gf{aa\,c_q}{c_m^\dagger}_\omega\\
\nonumber
&&+\sum_q M^\dagger_{lq}\gf{(a^\dagger a+1)\,c_q}{c_m^\dagger}_\omega\\
&&+\sum_{pq}M^\dagger_{pq}\gf{c_p^\dagger c_q c_l}{c_m^\dagger}_\omega\, .
\label{eq:Fm_exact}
\end{eqnarray}
Similarly, using $A=a^\dagger c_l$,
\begin{eqnarray}
\nonumber
(\omega-\ve_l+\Omega)\,F^+_{lm}(\omega)&=&\ev{a^\dagger}\delta_{lm}
+\sum_q M_{lq}\gf{a^\dagger a\,c_q}{c_m^\dagger}_\omega\\
\nonumber
&&+\sum_q M^\dagger_{lq}\gf{a^\dagger a^\dagger c_q}{c_m^\dagger}_\omega\\
&&-\sum_{pq}M_{pq}\gf{c_p^\dagger c_q c_l}{c_m^\dagger}_\omega\,.
\label{eq:Fp_exact}
\end{eqnarray}
Equations \eqref{eq:Fm_exact} and \eqref{eq:Fp_exact} contain a single fermion annihilator multiplied by a \emph{neutral, bilinear} operator ($aa$, $a^\dagger a$, $c_p^\dagger c_q$). To proceed, one introduces a decoupling scheme that replaces each such bilinear operator by its average in a reference state, keeping the remaining single operator dynamical. In our perturbative scheme, the reference state is the uncorrelated product (frozen frame)
$\rho_0=|{\rm FS}\rangle\langle{\rm FS}|\otimes\rho_B$, with $\rho_B=\sum_n P_n\,|n\rangle\langle n|$ so that $\ev{a^\dagger a}_0=\sum_n n P_n\equiv n_B$. Here $|{\rm FS}\rangle$ is the bare Fermi sea of $H_0$ at chemical potential $\mu$ . Hence: $\ev{c_p^\dagger c_q}_0=\delta_{pq}f_p$, $\ev{c_pc_q}_0=0$, $\ev{a}_0=\ev{aa}_0=\ev{a^\dagger a^\dagger}_0=0$, $\ev{a^\dagger a}_0=n_B$, and $\ev{a^{(\dagger)}c_p^\dagger c_q}_0=0$, with $f_p=f(\ve_p-\mu)$ the Fermi function.
The last relation is what ``uncorrelated'' means: no electron--photon correlations, i.e.\ no admixture of $|{\rm FS},1\rangle$ (one photon $+$ one particle--hole pair) in the reference state. 

For the bilinear boson operator we write $O=\ev{O}_0+\delta O$, and then keep $\ev{O}_0$ times the remaining operator, and drop the Green function that contains the fluctuation $\delta O$. By doing that, the dropped terms correspond to a fermion propagating while the boson number fluctuates around $n_B$, which start a two-photon process. The product $c_p^\dagger c_qc_l$ is decoupled by Hartree--Fock (Wick) contraction,
\begin{equation}
c_p^\dagger c_q c_l\;\to\;\ev{c_p^\dagger c_q}_0\,c_l-\ev{c_p^\dagger c_l}_0\,c_q
=\delta_{pq}f_p\,c_l-\delta_{pl}f_l\,c_q ,
\label{eq:HF}
\end{equation}
since the anomalous pairings $\ev{c_qc_l}_0$ vanish. Inserting this into the last term of \eqref{eq:Fm_exact} one gets 
\begin{equation}
\sum_{pq}M^\dagger_{pq}\gf{c_p^\dagger c_qc_l}{c_m^\dagger}_\omega\;\to\;
\sum_p M^\dagger_{pp}f_pG_{lm}(\omega)-f_l\sum_q M^\dagger_{lq}\,G_{qm}(\omega)\,.
\end{equation}
Note that $\sum_pM^\dagger_{pp}f_p=\ev{\sum_{pq}c_p^\dagger M^\dagger_{pq}c_q}_0$ is the mean ``force'' on the boson. In a stationary state $\mathrm{i}\partial_t\langle a\rangle=0$, so $\langle\sum c_p^\dagger M^\dagger_{pq}c_q\rangle=-\Omega\langle a\rangle$, which vanishes since $\langle a\rangle=0$ (no equilibrium current). If not, it would signal a displaced boson and the expansion should be done around the displaced (natural) frame. The same procedure can be applied to \eqref{eq:Fp_exact}. Putting everything together, 
\begin{eqnarray}
\nonumber
(\omega-\ve_l-\Omega)\,F^-_{lm}(\omega)&=&(n_B+1-f_l)\sum_q M^\dagger_{lq}\,G_{qm}(\omega)\,,\\
(\omega-\ve_l+\Omega)\,F^+_{lm}(\omega)&=&(n_B+f_l)\sum_q M_{lq}\,G_{qm}(\omega)\,, 
\end{eqnarray}
and replacing into \eqref{eq:step1},
\begin{equation}
(\omega-\ve_n)G_{nm}(\omega)=\delta_{nm}+\sum_q\Sigma_{nq}(\omega)G_{qm}(\omega)\,
\end{equation}
or, in matrix notation, $\bm{G}(\omega)=\big[\omega-\bm{H}_0-\bm{\Sigma}(\omega)\big]^{-1}$ with
\begin{equation}
\Sigma_{nq}(\omega)=\sum_l\left[\frac{M_{nl}\,(n_B+1-f_l)\,M^*_{ql}}{\omega-\ve_l-\Omega}+\frac{M^*_{ln}\,(n_B+f_l)\,M_{lq}}{\omega-\ve_l+\Omega}\right]
\label{eq:sigma}\,.
\end{equation}


\end{document}